\documentclass[lettersize,journal]{IEEEtran}
\usepackage{amsmath,amsfonts}
\usepackage{algorithmic}
\usepackage{algorithm}
\usepackage{array}
\usepackage[caption=false,font=normalsize,labelfont=sf,textfont=sf]{subfig}
\usepackage{textcomp}
\usepackage{stfloats}
\usepackage{url}
\usepackage{verbatim}
\usepackage{cite}
\usepackage{makecell}
\usepackage{graphicx}
\usepackage{booktabs}
\usepackage{mathtools}
\usepackage{amssymb}
\usepackage{enumitem}

\usepackage{hyperref}
\hypersetup{
    colorlinks=true,
    linkcolor=blue,
    urlcolor=blue,
    citecolor=blue
}

\begin{document}

\title{Intelligent Driver Monitoring During Automation Supervision: Driver-Specific Gaze Modeling and Probabilistic Deviation Detection}

\author{Jaeyoon Kim,~\IEEEmembership{Student Member, IEEE}, and Junmin Wang,~\IEEEmembership{Fellow, IEEE}
\thanks{The authors are with the Walker Department of Mechanical Engineering at the University of Texas at Austin. (Corresponding Author: Junmin Wang) Emails: jaeyooni.kim@utexas.edu, jwang@austin.utexas.edu. The work was partially supported by the U.S. Department of Energy EcoCAR Program.}}

\maketitle

\begin{abstract}
An intelligent driver monitoring system (DMS) is instrumental for safe human--automation collaboration in automated driving systems (ADS). However, conventional gaze-based monitoring often relies on common heuristics that are insensitive to individual driver differences and driving context. 
Furthermore, fixed gaze criteria do not explicitly account for distinct driving context-related variation with departures from an individual's nominal gaze behavior. 
This paper presents a personalizable, uncertainty-aware framework for supervisory gaze modeling and probabilistic deviation detection in vehicle lane-keeping automation. Driver-specific gaze indicators are combined into an observed gaze behavior model, while a physically grounded function of road curvature and vehicle speed provides a contextualized nominal gaze baseline. Bootstrap ensembles quantify predictive means and uncertainties, which are propagated to a probabilistic deviation between both models. The proposed detector calculates probabilities for positive and negative deviations, and the nominal band, incorporates a context-dependent prior, and accumulates detection evidence using probability-ratio-based scoring. Human-in-the-loop driving simulator experiments with 12 drivers evaluate the framework across multiple scenarios. The proposed method detected deviations in all externally induced events, with few false-positive results in nominal driving. Furthermore, matched comparisons show favorable aggregate detection and false-alarm performance, while component ablations characterize the effects of the individual detector components. These results support personalized, context-aware detection of supervisory gaze deviations as a basis for an intelligent DMS.
\end{abstract}

\vspace{-2mm}
\section{Introduction}
\IEEEPARstart{T}{he} rapid advancement of vehicle automation technologies has introduced a parallel need for intelligent driver monitoring systems (DMS) that interpret how drivers visually engage with the roadway and supervise automation operation \cite{rahman2025driver}. Recent research has advanced the sensing capabilities of camera-based DMS \cite{dilmaghani2024optimization} and the association of driver gaze with the surrounding scenes \cite{zhou2025eraw}. Vision-based systems use multiple in-cabin views to assess driver takeover readiness \cite{rezaei2025driver, zhou2021using} and estimate gaze directions and attentional zones from in-vehicle images \cite{cheng2024you}. These capabilities provide a human-machine interface (HMI) between observable driver behavior and the automated vehicle \cite{mohammed2023intelligent}. However, for human-supervised automation, intelligent DMS must be able to interpret these visual measurements in relation to the driving contexts under which they occur \cite{yang2024sensor}. This motivates a behavioral modeling layer that complements gaze sensing and supports context-relative interpretation of driver visual supervision.

Gaze-based monitoring can describe not only where a driver looks, but also how gaze is distributed and changes. Gaze accumulation, duration, and frequency have been used to characterize driving behavior and anticipate maneuvers \cite{martin2018dynamics}, while task-aware studies demonstrate that the driving task and its surrounding context affect gaze allocation \cite{kotseruba2024understanding}. Experiments involving automated driving have also identified changes in gaze dispersion across speed and motion phases \cite{liu2023evaluation}. These findings suggest interpreting gaze measurements relative to their operating conditions \cite{kircher2024comparison}. For example, when a driver encounters a cyclist on a relatively undemanding road during automated driving, it could produce a clear change relative to that driver's baseline even if the resulting gaze supervisory descriptors remain smaller than those observed during monitoring of a demanding curved segment. A fixed absolute criterion would not explicitly distinguish these two different situations. For personalized DMS, a relevant question is whether the observed gaze behavior differs from what is nominal for the same driver under modeled driving conditions. Answering this question requires a contextualized baseline.

Prior studies address several complementary parts of this problem, incorporating context in gaze prediction \cite{hu2024context}: SCOUT+ uses route and map information derived from GPS data \cite{kotseruba2024scout+}, and DriverGaze360 extends gaze prediction to panoramic scenes and attended objects \cite{govil2026drivergaze360}. Recent work also models gaze trajectories conditioned on gaze history and the evolving environments \cite{palmer2026beyond}, while TTAGaze investigates personalized adaptation of gaze estimation \cite{wu2024ttagaze}. Research on driver distraction classification has also emphasized substantial inter-individual variability in eye-tracking signals \cite{fresta2025deep, yang2023quantitative}. These advances should be distinguished from personalization of a nominal supervisory behavioral model. Contextual inputs or an individually adapted gaze estimator do not specify how multiple measured gaze characteristics can be incorporated into a driver-specific representation, how that model normally varies during automated operation, or when an observed gaze behavior departure warrants a detection. Personalizable context-based modeling has also been investigated for lane-keeping automation (LKA)\cite{kim2025personalizable}. Building on these developments, this study handles a specific modeling and detection problem: learning an individualized, multi-metric representation of observed supervisory gaze and its nominal and contextualized baseline over the vehicle automation, then detecting positive and negative departures from that reference.

A personalized baseline model alone does not determine whether an observed discrepancy can trigger a deviation decision. Probabilistic gaze estimation has shown the value of representing input and annotation uncertainty \cite{zhong2024uncertainty}. Probabilistic confidence regions have been used to represent the uncertainty \cite{jha2022estimation}, and the work on appearance-based gaze tracking emphasizes the evaluation and calibration of estimated uncertainty \cite{zheng2026enhancing}. In the present setting, both the gaze-derived observation model and the contextualized nominal model are learned from finite data. Therefore, their discrepancy must be interpreted together with the uncertainty associated with those estimates. An instantaneous probability also does not summarize how evidence develops across successive observations. Sequential change detection methods address the tradeoff between responsiveness and false alarms by accumulating evidence relative to nominal behavior \cite{xie2021sequential, xie2023window}. The key factor lies in whether a signed deviation provides sufficiently strong and consistent evidence. Therefore, a supervisory gaze detector requires translating the direction, magnitude, uncertainty, and persistence of an observed-nominal difference into an operational decision, motivating a probabilistic framework.

\begin{figure*}[!t]
  \centering
  \subfloat[]{\includegraphics[width=0.95\textwidth]{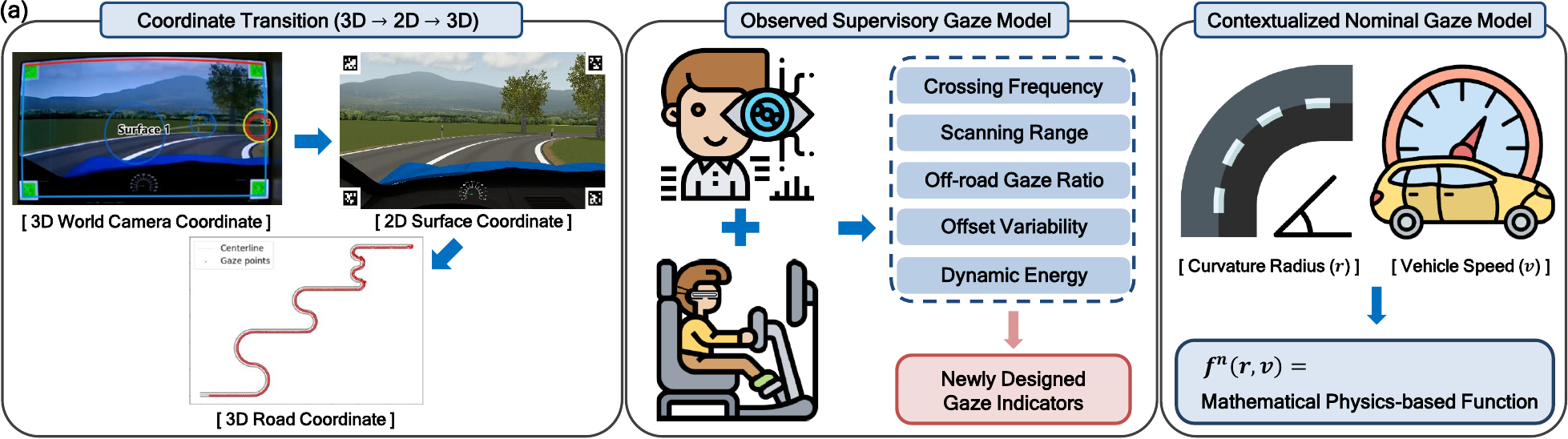}\label{fig:figure 1a}}\\[-5mm]
  \subfloat[]{\includegraphics[width=0.95\textwidth]{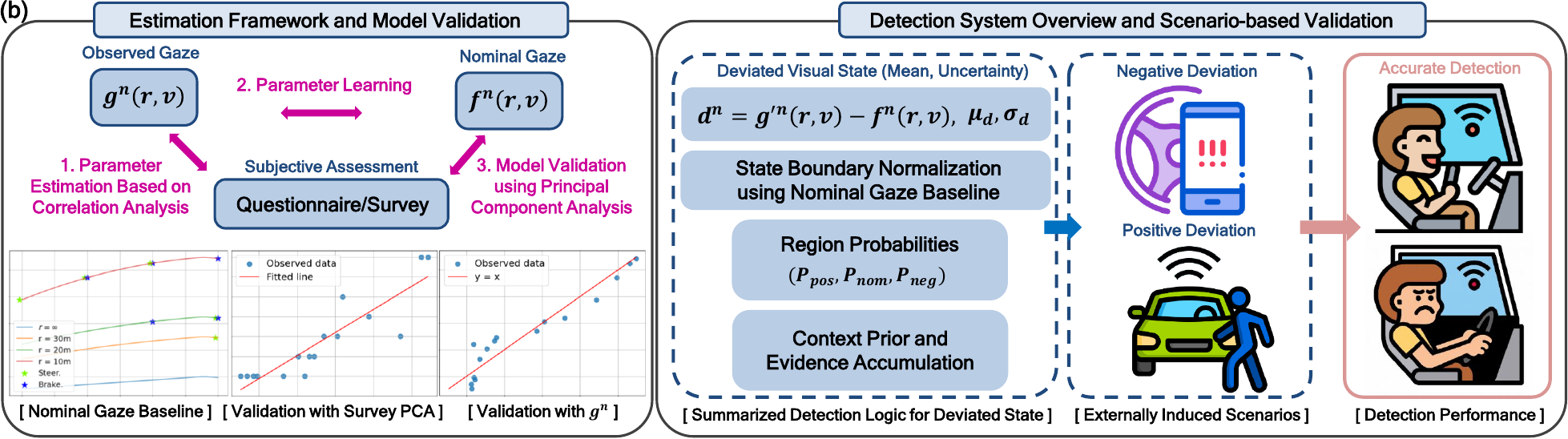}\label{fig:figure 1b}}\\[-5mm]
  \caption{An overall personalizable probabilistic framework for supervisory gaze behavior modeling and its deviation detection in vehicle lane-keeping automation.
  (a) Data preprocessing and model development. (b) Model optimization and detection system design.}
  \label{fig:figure 1}
  \vspace{-4mm}
\end{figure*}

To address this problem, we propose a personalizable framework for supervisory gaze modeling and probabilistic deviation detection. 
A driver-specific model characterizes the observed supervisory gaze behavior, while a contextualized nominal supervisory gaze baseline is an interpretable function of driving contexts on the same participant-specific representation. These representations are hereafter referred to as \emph{observed gaze} and \emph{nominal gaze} for brevity, respectively. Uncertainty is then quantified during model estimation and subsequently used in a probabilistic decision framework. It is further validated under various scenarios on a driving simulator with 12 drivers. 

The main contributions of this paper are as follows:
\begin{enumerate}[leftmargin=0pt, labelsep=0pt, itemindent=0pt, listparindent=0pt]
  \item[]\makebox[12pt][l]{1)}A personalized and context-aware supervisory gaze model: We develop a driver-specific gaze-indicator-based supervisory model and its contextualized nominal baseline on a common behavioral scale. This relationship enables observed gaze to be evaluated relative to both the individuals and driving contexts.
  \item[]\makebox[12pt][l]{2)}An uncertainty-aware probabilistic detection system: We propagate bootstrap-based uncertainty into an observed-nominal discrepancy and integrate probabilities. This detector identifies positive and negative deviations from the reference.
  \item[]\makebox[12pt][l]{3)}A comparative validation based on human-in-the-loop experiments: We evaluate the framework with 12 drivers across diverse contexts and scenarios. The results, including comparisons and ablations, demonstrate that the proposed method shows the best false-alarm and detection performance.
\end{enumerate}

\section{Personalizable, Multi-Characterized, and Context-Aware Supervisory Gaze Modeling}
\subsection{Framework Overview}
Supervisory gaze behavior is defined as the spatial and dynamic characteristics of a driver's gaze while monitoring automated driving. As shown in Fig.~\ref{fig:figure 1a}, raw gaze data collected from the eye-tracker camera coordinates are transformed into road-coordinated gaze trajectories rather than only to the camera image for capturing subtle supervisory gaze dynamics \cite{kim2025personalizable}. The new gaze indicators are then combined to form the personalized observed gaze model $g^n(r,v)$, where $n$ is the individual driver index, $r$ is the road curvature radius, and $v$ is the vehicle speed. In parallel, a physically motivated function of $r$ and $v$ defines the nominal gaze baseline $f^n(r,v)$. 
Questionnaire responses with a partial correlation analysis inform indicator selection and model estimation, while their principal component representation supports the model validation, as shown in Fig.~\ref{fig:figure 1b}. Model optimization, scale alignment, and bootstrap uncertainty quantification establish the observed-nominal discrepancy and its uncertainty. They are used to support the probabilistic decision of whether there is a positive or negative departure of observed gaze from the nominal baseline. Both externally induced scenarios and separately annotated driver-intervention cases provide complementary evaluations of baseline consistency and event-associated deviations.

\subsection{Experimental Setup and Scenarios}

\begin{figure}[htbp]
\centering
\includegraphics[width=0.9\linewidth]{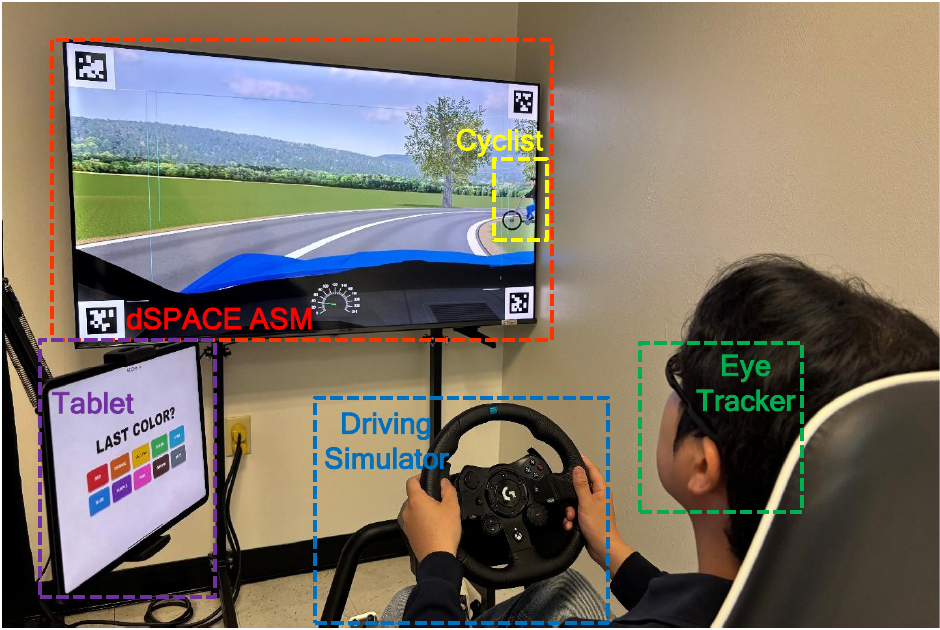}
\vspace{-2mm}
\caption{Experimental setup for human-in-the-loop experiments.}
\label{fig:figure 2}
\vspace{-3mm}
\end{figure}

This study involved 12 licensed drivers who owned personal vehicles and drove regularly. All experiments were conducted under an institutional review board (IRB)-approved protocol, and all participants provided informed consent. As shown in Fig.~\ref{fig:figure 2}, participants used a fixed-base driving simulator equipped with accelerator, brake, and steering controls \cite{terai2025behavioral} while wearing a Pupil Labs Neon eye tracker. Vehicle dynamics, LKA, road geometry, and the environments were implemented using dSPACE Automotive Simulation Models (ASM). Before data collection, participants completed practice sessions until they reported familiarity with the simulator. They were allowed to override the automation whenever they considered as necessary. The road consisted of long straight segments and repeated S-curves with radii of 30, 20, and 10 m, as shown in Fig.~\ref{fig:figure 1a}. Each run used an automated target speed of 40, 50, 55, 60, or 70 kph, and the order of the trials was randomized. 40, 50, 60, and 70 kph were used as training conditions for model development, whereas 55 kph was reserved as a held-out condition for validation. Challenging driving contexts were deliberately included to explore the limits of LKA and supervisory gaze behavior.


The experimental scenarios consisted of three sessions. The nominal session contained no externally induced triggers and included all speed conditions. The cyclist session introduced a cyclist approaching the roadside during the mildest curved segment. The cyclist temporarily disappeared from view due to the S-curve geometry, reappeared, and stopped immediately before crossing the road. This design intentionally induced intensified supervision by making the driver aware of both the cyclist's presence and the possibility of a sudden road entry in advance. This scenario also elicited event-associated changes in supervisory gaze against a relatively mild geometric context. The secondary task session introduced a tablet activated at random times, requesting a simple Stroop game. In particular, the second run required the driver to remember the last color from the previous turn, imposing an additional mental demand to monitoring. Since they did not know when the task would appear, the unpredictable task onset was intended to introduce an anticipatory task demand. Gaze samples during direct tablet interaction were excluded from the analysis because they did not reflect supervisory gaze behavior. Both externally induced sessions were also performed at 40 and 55 kph. The manipulated scenarios were intended to extract contrasting gaze responses. After each nominal driving run, participants completed a perceived visual task demand questionnaire, developed under IRB approval, on a 0--10 scale. They rated the straight and each curve separately. Colored signs marking the segments helped recall, and one common rating was assigned to the repeated straight segments within each run.

\subsection{Observed Gaze Modeling with Road-Referenced Indicators}
Observed gaze is modeled using comprehensive indicators, reflecting the dynamics and multidimensional characteristics of visual monitoring in automated driving. Unlike gaze descriptions that focus on coarse proxies, these measures quantify how the driver's gaze moves, spreads, alternates, and departs. To improve robustness for downstream uncertainty quantification and detection, all indicators are evaluated over fixed spatial windows along the road, with validity checks for temporal continuity and within-segment consistency. Indicators are computed only when sufficient valid samples and spatial support are available. Input normalization is applied using the reference statistics established during model development.



For driver $n$, the observed gaze model at road position $s$ is
\begin{equation}
g^n(s) = b_g^n + \sum_{k \in \mathcal{S}_n} w_k^n I_k^n(s),
\label{eq:observed_gaze}
\end{equation}
where $b_g^n$ is the intercept, $\mathcal{S}_n$ is the selected indicator subset, $I_k^n(s)$ is the $k$-th gaze indicator, and $w_k^n$ is its driver-specific weight. The observed gaze output at $s$ associated with each driving condition is used as the response at the corresponding $(r(s),v(s))$. This formulation allows the model to be personalizable while preserving interpretability, since each term corresponds to a physically meaningful component of visual behavior. For compactness, participant superscripts are omitted from the following indicator definitions. Let $W$ denote a fixed spatial bin along the road, $\mathcal{V}_{\mathrm{valid}}(W)$ its valid gaze samples, and $\mathcal{E}_{\mathrm{valid}}(W)$ its valid consecutive sample pairs satisfying continuity and segment-consistency conditions. Let $\mathbf{p}_i = [x_i, y_i]^{\top}$ be the road-coordinated projection of gaze sample $i$, $d_i$ its signed lateral offset from the ego-lane centerline, and $\Delta t_i=t_{i+1}-t_i>0$ the sample interval. The distance traveled over the valid support is denoted by $L_{\mathrm{valid}}$. The indicators used in this study are summarized in Table~\ref{tab:table 1}.

\begin{table}[t]
\centering
\caption{Definitions of the gaze indicators used in this study.}
\label{tab:table 1}
\small
\setlength{\tabcolsep}{6pt}
\renewcommand{\arraystretch}{1.05}
\vspace{-2mm}
\begin{tabular}{@{}ll@{}}
\toprule
Acronym & Description \\
\midrule
CCF & Centerline Crossing Frequency \\
MSR & Maximum Scanning Range \\
ORR & Off-Road Ratio \\
COV & Centerline Offset Variability \\
DSE & Dynamic Scanning Energy \\
\bottomrule
\end{tabular}
\vspace{-6mm}
\end{table}

CCF measures how frequently the gaze trajectory alternates across the centerline, and it is defined as
\begin{equation}
\mathrm{CCF}(W) = \frac{N_{\mathrm{sign,chg}}(W)}{L_{\mathrm{valid}}(W)},
\end{equation}
where $N_{\mathrm{sign,chg}}(W)$ counts hysteresis-filtered sign changes of $d_i$. CCF describes the intensity of repeated left-right alternation around the lane-centered reference rather than the number of raw sign crossings by small measurement fluctuations.

MSR quantifies the spatial extent of local gaze shifts between valid samples within a road segment. The step length is defined as $\lVert \mathbf{p}_{i+1} - \mathbf{p}_i \rVert_2$, and the indicator is computed as
\begin{equation}
\mathrm{MSR}(W) = Q_{99} \left( \left\{ \lVert \mathbf{p}_{i+1} - \mathbf{p}_i \rVert_2 \mid (i, i+1) \in \mathcal{E}_{\mathrm{valid}}(W) \right\} \right),
\end{equation}
where $Q_{99}(\cdot)$ denotes the 99th percentile. It is used instead of the maximum to preserve the upper tail of gaze movement magnitude while reducing sensitivity to transient spikes.

ORR measures the proportion of valid time during which the gaze lies outside of the road. The ORR is calculated as
\begin{equation}
\mathrm{ORR}(W) =
\frac{
\sum_{(i,i+1)\in \mathcal{E}_{\mathrm{valid}}(W)} \Delta t_i \,
\mathbf{1}\!\left(\mathbf{p}_{i} \notin \mathcal{R}(W)\right)
}{
\sum_{(i,i+1)\in \mathcal{E}_{\mathrm{valid}}(W)} \Delta t_i
},
\end{equation}
where $\mathbf{1}(\cdot)$ is the indicator function and $\mathcal{R}(W)$ is the reference road region. This quantity reflects the tendency of the driver’s gaze to remain outside the nominal road zone.

COV captures the variability in lateral gaze offsets and is
\begin{equation}
\mathrm{COV}(W) = \operatorname{std}\!\left( \left\{ d_i \mid i \in \mathcal{V}_{\mathrm{valid}}(W) \right\} \right),
\end{equation}
where it shows how the gaze disperses around the centerline.

DSE combines the magnitude and frequency of gaze motion into an energy-like measure. After excluding discontinuous intervals and applying local outlier removal to suppress abnormal spikes, the indicator is computed as
\begin{equation}
\mathrm{DSE}(W) =
\frac{1}{L_{\mathrm{valid}}(W)}
\sum_{(i,i+1)\in \mathcal{E}_{\mathrm{valid}}^{*}(W)}
\frac{\lVert \mathbf{p}_{i+1} - \mathbf{p}_i \rVert_2^2}{\Delta t_i},
\end{equation}
where $\mathcal{E}_{\mathrm{valid}}^{*}(W)$ denotes the filtered valid interval set. This indicator captures the intensity of visual exploration by jointly accounting for how far and how rapidly the gaze moves. These newly designed indicators provide multiple, structured, and complementary aspects of supervisory gaze while retaining component definitions. Rather than relying on a single metric, their combined model in~\eqref{eq:observed_gaze} allows characterization of each driver through driver-specific indicator subsets and weights.


\subsection{Contextualized Nominal Gaze Baseline Modeling}
Nominal gaze represents the participant-specific baseline of the modeled supervisory gaze representation during nominal LKA. In this study, it is conditioned on road curvature radius $r$ and vehicle speed $v$. These variables are fundamental descriptors of road geometry and vehicle motion and remain well-defined across the driving conditions \cite{schnebelen2019looking}. They were also systematically varied in the experimental design, providing a compact and interpretable basis for modeling nominal context-related variation. This choice does not imply that other factors do not affect the visual search dynamics. Rather, $f^n(r,v)$ represents the relationship investigated under the specified nominal experimental conditions. Externally induced triggers are not included as baseline predictors because they are used to evaluate deviations from that relationship. Therefore, this study focuses on a compact and transferable baseline that can serve as a standard reference and separate the baseline-conditioning variables used to assess deviation detection.


For participant $n$, the nominal model is defined as
\begin{equation}
\begin{split}
f^n(r, v) =\;& \alpha^n \frac{1}{r}
+ \beta^n \frac{(v - v_{\mathrm{th}}^n)^2}{r} \\
&+ \gamma^n (v - v_{\mathrm{th}}^n)\,\tanh\!\big(k (v - v_{\mathrm{th}}^n)\big)
+ \delta^n ,
\end{split}
\end{equation}
where the $\alpha^n$ term represents variation related to curvature itself, and the $\beta^n$ term reflects the increase in lane-keeping difficulty under higher lateral acceleration-like effects. $v_{\mathrm{th}}^n$ denotes the threshold speed at which participant $n$ exhibits the driver-specific supervision demand. The $\gamma^n$ term supplies a smooth nonlinear dependence on displacement from this speed center, with $k$ controlling its smoothness. 
The constant $\delta^n$ describes residual baseline offsets. The model combines a physically and geometrically motivated structure with driver-specific parameters estimated from nominal gaze observations.



\section{Model Estimation, Calibration, and Uncertainty Quantification}
\subsection{Driver-Specific Indicator Selection}
Drivers' supervision strategy can exhibit substantial variability, and even similar gaze behaviors may carry different intentions and levels of importance across drivers. Therefore, the proposed approach does not employ all gaze indicators and subjective evaluation metrics. We perform a personalized selection procedure that retains only the measures that are significantly correlated with each driver's subjective visual task demand. The estimation design comprises four nominal speeds and four road geometries, giving 16 condition-level records. The questionnaire metrics comprise five dimensions in the training record $j$:
\begin{equation}
\mathbf{z}_j^{n}=
\left[
z_{\mathrm{mental},j}^{n},
z_{\mathrm{physical},j}^{n},
z_{\mathrm{effort},j}^{n},
z_{\mathrm{frustration},j}^{n},
z_{\mathrm{attentional},j}^{n}
\right]^{\top},
\label{eq:survey items}
\end{equation}
where these responses describe distinct aspects of perceived demand during visual monitoring. Since vehicle speed $v$ and road curvature $1/r$ can act as common confounding factors, partial correlation is used to control for these two contextual variables. Multiplicity is addressed using false-discovery-rate (FDR) correction. The resulting statistically meaningful gaze indicators form a driver-specific subset ${S}_n$,
\begin{equation}
\mathcal{S}_n \subseteq \{1, 2, 3, 4, 5\},
\end{equation}
where this screening identifies associations conditional on the selected contextual covariates. A scalar regression target $y$ is constructed as a nonnegative weighted combination of the questionnaire responses:
\begin{equation}
y_j^n(\boldsymbol{\omega})=\boldsymbol{\omega}^{\top}\mathbf{z}_j^n,
\qquad \omega_\ell\geq 0,\qquad \sum_{\ell=1}^{5}\omega_\ell=1.
\label{eq:survey_target}
\end{equation}

Let $\mathcal{T}_n$ denote the retained questionnaire-item
indices for participant $n$. The target weights satisfy
$\omega_{\ell}=0$ for all $\ell\notin\mathcal{T}_n$. For each candidate, an Elastic Net model predicts the resulting target from the selected gaze indicators using four-fold cross-validation. The driver-specific weights are selected:
\begin{equation}
\boldsymbol{\omega}_n^{\star}
=
\underset{\boldsymbol{\omega} \in \Omega}{\arg\max}\;
R_{\mathrm{OOF}}^{2}
\left(
\mathbf{y}^{n}(\boldsymbol{\omega}),
\widehat{\mathbf{y}}_{\mathrm{EN,OOF}}^{\,n}(\boldsymbol{\omega})
\right),
\label{eq:optimal_omega}
\end{equation}
where $\Omega$ is the candidate weight grid, and $R_{\mathrm{OOF}}^{2}$ is computed from the pooled out-of-fold predictions. The resulting target is $y^n_j=y^n_j(\boldsymbol{\omega}_n^{\star})$. This procedure provides an internal criterion to construct the personalized response variable.




\subsection{Model Estimation and Uncertainty Quantification}
Given the selected indicators and survey-derived target, the observed gaze model is optimized using Bayesian ridge regression to estimate $b_g^n$ and $w_k^n$ in~\eqref{eq:observed_gaze}. This choice regularizes the coefficient estimates for the limited driver-specific dataset and provides a predictive uncertainty. Let $\mathbf{x}^n_j$ denote the selected gaze-indicator inputs for condition $j$ so that we denote $g^n(\mathbf{x}^n_j)=\bar{g}_{j}^{\,n}$ from~\eqref{eq:observed_gaze}. The nominal model's parameters are estimated through nonlinear least squares
\begin{equation}
\begin{aligned}
\widehat{\boldsymbol{\theta}}_f^n
&=
\underset{\boldsymbol{\theta}}{\arg\min}
\sum_{j=1}^{16}
\left[\bar{g}_{j}^{\,n}-f^n(r_j,v_j;\boldsymbol{\theta})\right]^2,
\\[1mm]
\boldsymbol{\theta}_{f}^{\,n}
&=
\begin{bmatrix}
\alpha^{n}, 
\beta^{n},
\gamma^{n},
\delta^{n},
v_{th}^{n}
\end{bmatrix}^{\top}.
\end{aligned}
\label{eq:parameter_estimation}
\end{equation}

Residual bootstrap ensembling is then applied separately to both gaze models to reflect variability. Bootstrap responses are generated by adding residuals sampled with replacement to the fitted responses, while retaining the original predictor values. The observed and nominal models are refitted over 300 and 200 bootstrap refits, respectively. The resulting ensembles characterize uncertainty conditional on the selected model specification and development records. For both models $p\in\{f,g\}$, the within-member variance is
\begin{equation}
u_{p,b}^{n\,2}(s)
=
\mathbf{J}_{p,b}^{n}(s)
\mathbf{C}_{p,b}^{n}
\mathbf{J}_{p,b}^{n}(s)^{\top}
+
\widehat{\tau}_{p,b}^{n\,2},
\label{eq:nominal_predictive_variance}
\end{equation}
where $\mathbf{J}_{p,b}^{n}$ is the prediction Jacobian with respect to the fitted parameters. For the observed model, $\mathbf{C}_{g,b}^{n}$ is the posterior covariance of the regression weights, and $\widehat{\tau}_{g,b}^{n\,2}$ is the noise variance by Bayesian ridge regression. For the nominal model, $\mathbf{C}_{f,b}^{n}$ is the estimated nonlinear least-squares parameter covariance, and $\widehat{\tau}_{f,b}^{n\,2}$ is the residual variance estimated using the residual degrees of freedom. At position $s$, the observed model is evaluated using $\mathbf{x}^n(s)$, whereas the nominal model is assessed using $r(s)$ and $v(s)$. For either model $h\in\{g,f\}$, let $m_{h,b}^{n}(s)$ and $u_{h,b}^{n\,2}(s)$ denote the predictive mean and variance. The ensemble moments are summarized as
\begin{equation}
\begin{aligned}
\mu_h^{n}(s)
&=
\frac{1}{B_h}
\sum_{b=1}^{B_h}
m_{h,b}^{n}(s),
\\[1mm]
\sigma_h^{n\,2}(s)
&=
\frac{1}{B_h}
\sum_{b=1}^{B_h}
u_{h,b}^{n\,2}(s)
\\
&\quad
+
\frac{1}{B_h-1}
\sum_{b=1}^{B_h}
\left[
m_{h,b}^{n}(s)
-
\mu_h^{n}(s)
\right]^2,
\end{aligned}
\label{eq:ensemble_moments}
\end{equation}
where $B_h$ is the number of retained bootstrap fits. 
This construction combines the average within-model predictive variance with the sample variance of the bootstrap prediction means.

\subsection{Nominal Scale Alignment and Deviation Propagation}
The nominal model is estimated from condition-level observed-gaze values, while the observed model is evaluated over moving spatial windows along the trajectory. Differences between these processing resolutions can result in scaling differences \cite{levi2022evaluating}. An affine calibration is applied to align the observed output with the nominal baseline before introducing the deviation. Importantly, this calibration step does not modify the deviation $d^n$ directly. Rather, it aligns the two model outputs onto a comparable operational scale. The calibration coefficients are identified from nominal straight-road anchor data, where supervisory driving is expected to be most stable. The first straight segment is excluded from the anchor data to reduce the influence of initial adaptation or settling effects. The calibrated observed gaze $g^{\prime n}$ is

\begin{equation}
g^{\prime n}(s)=a_n g^{n}(s)+b_n,
\label{eq:observed_model_calibration}
\end{equation}
where $a_n$ and $b_n$ are personalized scaling and offset coefficients for nominal target-speed conditions, respectively. For all externally induced scenarios, the coefficients were transferred without refitting from the nominal runs at the same target speed. For the probabilistic decision stage, the model output distributions are summarized by Gaussian approximations:
\begin{equation}
\begin{aligned}
g^n(s) &\overset{\mathrm{approx}}{\sim}
\mathcal N\!\left(\mu_g^n(s),[\sigma_g^n(s)]^2\right),\\
f^n(s) &\overset{\mathrm{approx}}{\sim}
\mathcal N\!\left(\mu_f^n(s),[\sigma_f^n(s)]^2\right),
\end{aligned}
\label{eq:gaze_model_gaussian_approximations}
\end{equation}
where $\mu$ and $\sigma^2$ are the predictive mean and variance, evaluated at the local context $(r(s),v(s))$. These distributions describe uncertainty in the fitted model outputs. Based on ~\eqref{eq:gaze_model_gaussian_approximations} with~\eqref{eq:observed_model_calibration}, the aligned moments are
\begin{equation}
\begin{aligned}
\mu_{g'}^n(s)&=a_n\mu_g^n(s)+b_n,\\
\sigma_{g'}^n(s)&=|a_n|\sigma_g^n(s).
\end{aligned}
\label{eq:alignment_moments}
\end{equation}

The supervisory gaze deviation is defined as
\begin{equation}
d^n(s)=g^{\prime n}(s)-f^n(s),
\label{eq:gaze_deviation}
\end{equation}
\begin{equation}
\mu_d^n(s)=\mu_{g'}^n(s)-\mu_f^n(s).
\label{eq:deviation_mean}
\end{equation}

The variance of the deviation depends on the covariance:
\begin{equation}
\begin{aligned}
\operatorname{Var}[d^n(s)]={}&[\sigma_{g'}^n(s)]^2+[\sigma_f^n(s)]^2-2\operatorname{Cov}\!\left(g^{\prime n}(s),f^n(s)\right),
\end{aligned}
\label{eq:deviation_variance_general}
\end{equation}
where the present implementation constructs their ensembles separately and does not estimate their cross-covariance directly. The detector therefore uses the working approximation
\begin{equation}
[\sigma_d^n(s)]^2
\approx[\sigma_{g'}^n(s)]^2+[\sigma_f^n(s)]^2.
\label{eq:deviation_variance_approximation}
\end{equation}

The probabilistic deviation is represented as 
\begin{equation}
d^n(s)\overset{\mathrm{approx}}{\sim}
\mathcal N\!\left(\mu_d^n(s),[\sigma_d^n(s)]^2\right),
\label{eq:probabilistic_gaze_deviation}
\end{equation}
where this representation summarizes the magnitude, direction, and estimated uncertainty of the observed-nominal difference. Positive and negative deviations are larger and smaller values of the personalized gaze relative to its contextualized nominal baseline.




\begin{figure}[!t]
  \centering
  \subfloat[]{\includegraphics[width=\linewidth]{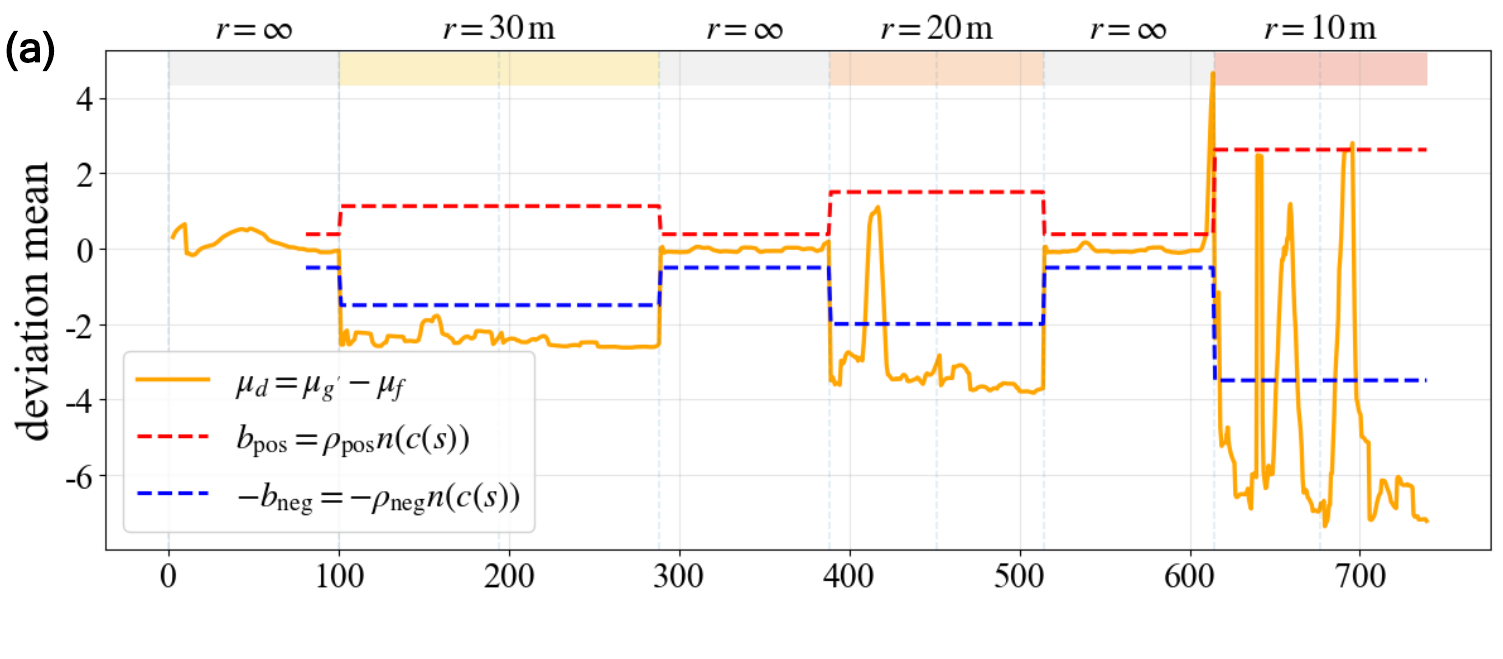}\label{fig:figure 3a}}\\[-9.5mm]
  \subfloat[]{\includegraphics[width=\linewidth]{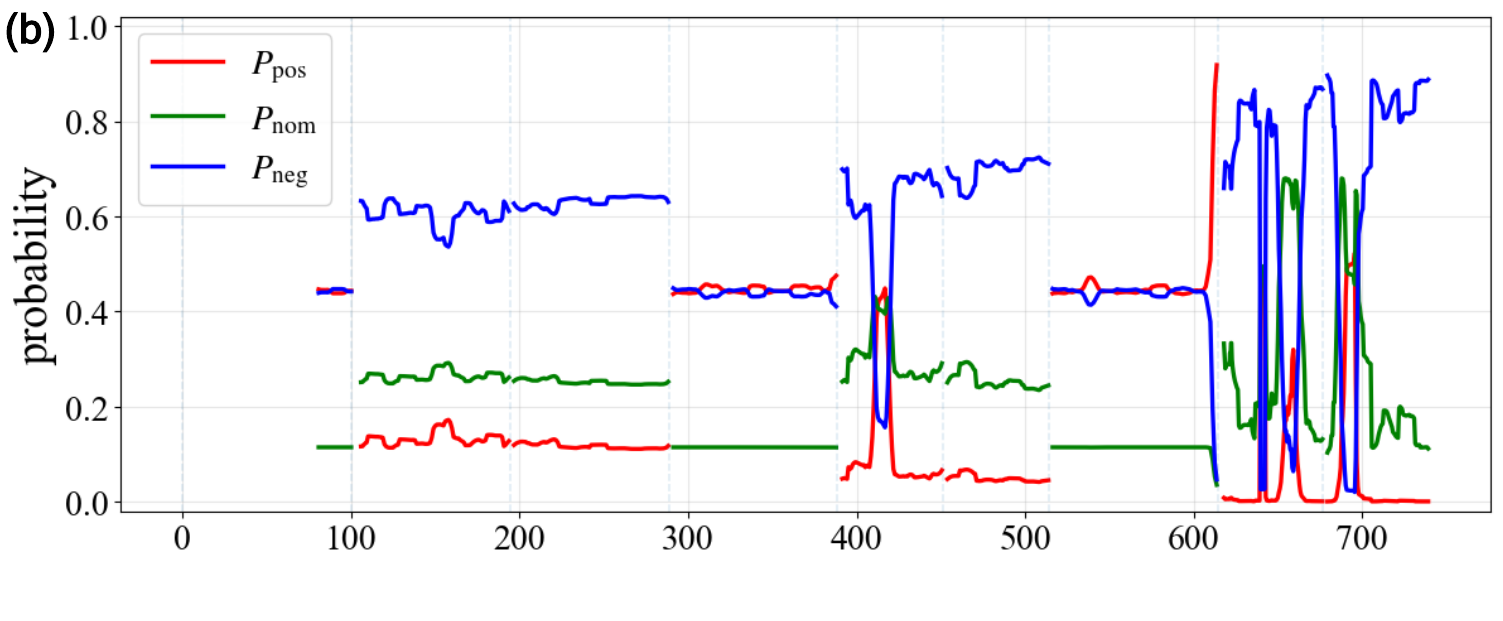}\label{fig:figure 3b}}\\[-9.5mm]
  \subfloat[]{\includegraphics[width=\linewidth]{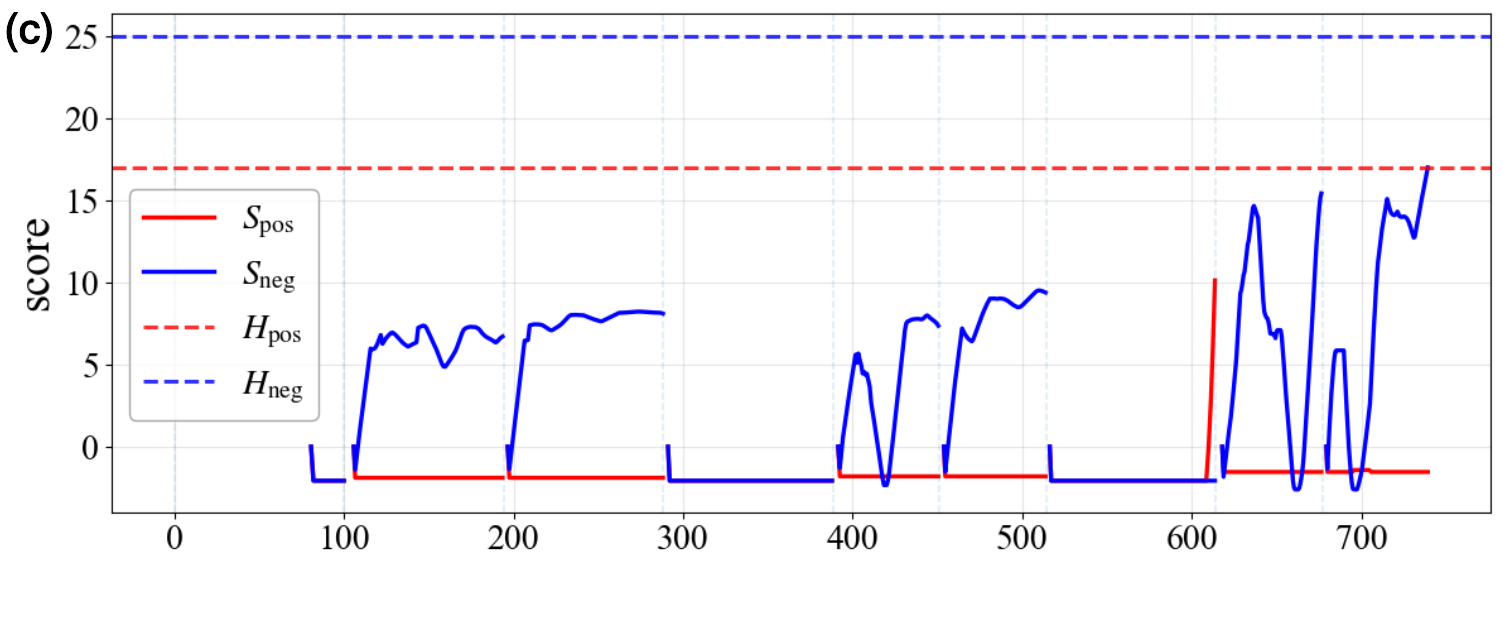}\label{fig:figure 3c}}\\[-9.5mm]
  \subfloat[]{\includegraphics[width=\linewidth]{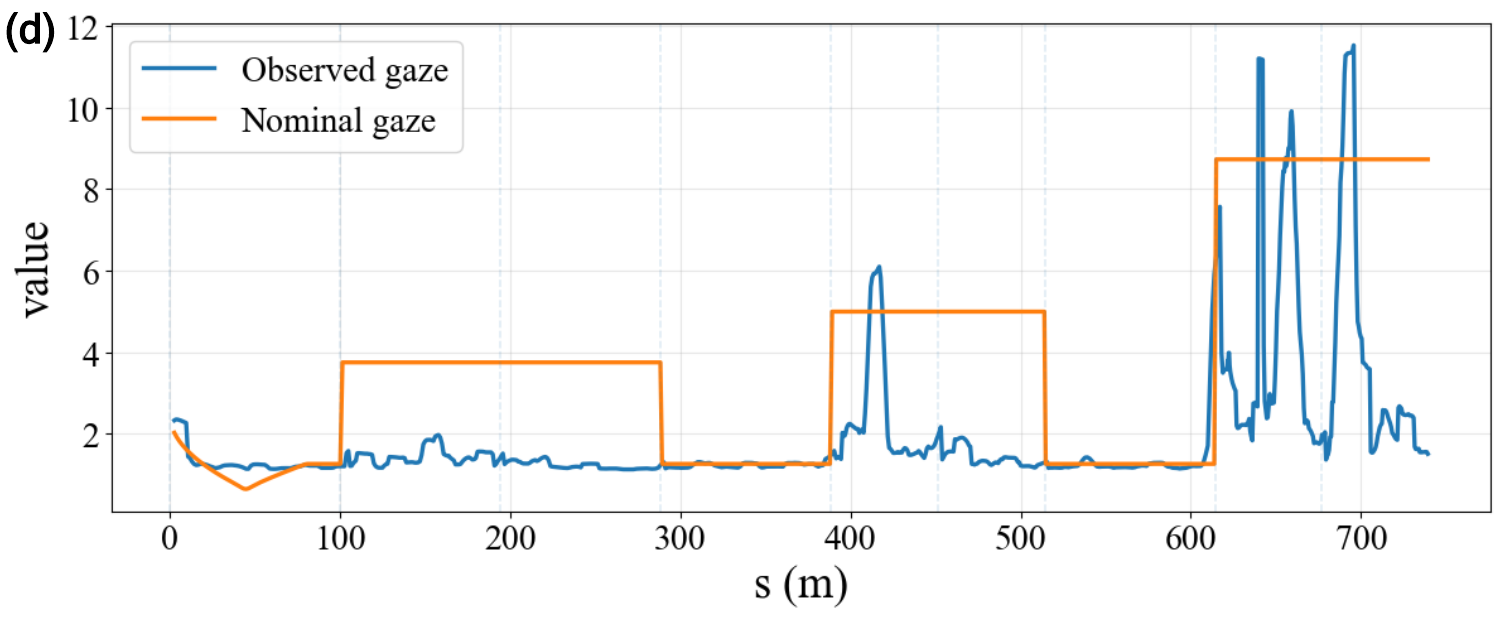}\label{fig:figure 3d}}\\[-6mm]
  \caption{Representative illustration of the probabilistic gaze-deviation detector during nominal driving. (a) Deviation mean and normalized deviation boundaries. (b) Probability assigned to positive, nominal, and negative deviation regions. (c) Evidence scores with thresholds after incorporating the weak driving-context prior. (d) Observed gaze and nominal gaze profiles.}
  \label{fig:figure 3}
  \vspace{-6mm}
\end{figure}

\section{Uncertainty-Aware Probabilistic Deviation Detection System Logic}
\subsection{Normalization Relative to the Nominal Baseline}
Given the probabilistic deviation~\eqref{eq:probabilistic_gaze_deviation}, its interpretation should account for the scale of the nominal baseline: an identical absolute discrepancy can represent different relative deviations across driving contexts. In particular, the identical residual corresponds to a much larger relative deviation when the nominal baseline is lower than when it is high. Therefore, the nominal model serves both as the reference prediction and as the scale for defining interpretable deviations. With this context, we define the normalization scale as
\begin{equation}
n\!\left(c(s)\right)=\max\!\left(\mu_f^{n}(s),\,\eta\right),
\end{equation}
where $\kappa(s)$ is the road curvature, $v(s)$ is the vehicle speed, and $c(s)$ is the local driving context $c(s)=(\kappa(s),v(s)), \kappa(s)=1/r(s)$. $\eta>0$ prevents the scale from approaching zero. The positive and negative deviation boundaries are

\begin{equation}
b_q(s)=\rho_q\,n\!\left(c(s)\right),
\qquad
q\in\{\mathrm{pos},\mathrm{neg}\},
\end{equation}
where \(\rho_{\mathrm{pos}}\) and \(\rho_{\mathrm{neg}}\) are direction-specific proportionality constants. The reference-consistent region is $-b_{\mathrm{neg}}(s)\le d^n(s) \le b_{\mathrm{pos}}(s)$. This formulation is equivalent to comparing the normalized deviation $d^n(s)/n(c(s))$ with directional tolerances. Fig.~\ref{fig:figure 3} describes a representative participant's probabilistic deviation detection process during nominal driving. The vehicle speed is initialized at $s=0$ and increases with constant acceleration to the target speed defined in the training set. The detection logic is applied only after the target speed is reached. Fig.~\ref{fig:figure 3a} illustrates the deviation mean and the corresponding scaled boundaries. The boundaries vary with the nominal baseline, which enables a context-aware interpretation, as the vehicle drives straight and curved road segments.


\subsection{Deviation Region Probabilities}
The Gaussian approximation of the deviation allows uncertainty to be incorporated through the probability mass assigned to each deviation region. Let
\begin{equation}
z_{\mathrm{pos}}(s)=
\frac{b_{\mathrm{pos}}(s)-\mu_d^{n}(s)}{\sigma_d^{n}(s)},
z_{\mathrm{neg}}(s)=
\frac{-b_{\mathrm{neg}}(s)-\mu_d^{n}(s)}{\sigma_d^{n}(s)}.
\end{equation}

The positive, negative, and nominal-region probabilities are
\begin{equation}
P_{\mathrm{pos}}(s)=
Pr(d^n(s)>b_{\mathrm{pos}}(s))=
1-\Phi\!\left(z_{\mathrm{pos}}(s)\right),
\end{equation}
\begin{equation}
P_{\mathrm{neg}}(s)=
Pr(d^n(s)<-b_{\mathrm{neg}}(s))
=\Phi\!\left(z_{\mathrm{neg}}(s)\right),
\end{equation}
\begin{equation}
\begin{split}
P_{\mathrm{nom}}(s)
&= Pr\!\left(-b_{\mathrm{neg}}(s)<d^n(s)<b_{\mathrm{pos}}(s)\right) \\
&= \Phi\!\left(z_{\mathrm{pos}}(s)\right)
 - \Phi\!\left(z_{\mathrm{neg}}(s)\right),
\end{split}
\end{equation}
where \(\Phi(\cdot)\) is the standard cumulative distribution function. These probabilities are nonnegative and sum to one. The probabilities characterize the location of the modeled deviation relative to the prescribed boundaries. These three quantities describe the uncertainty-aware plausibility of positive, nominal, and negative supervisory gaze deviation. For example, when the deviation mean $\mu_d$ lies below the lower boundary in Fig.~\ref{fig:figure 3a}, the negative deviation probability in Fig.~\ref{fig:figure 3b} becomes dominant after incorporating the deviation uncertainty $\sigma_d$ during the first curved segment. When the deviation moves back into the nominal range or exceeds the upper boundary, the nominal or positive region probability increases. However, these probabilities alone are not sufficient for direct detection of deviations because they only reflect instantaneous compatibility and do not account for temporal persistence or the strength of the evidence.


\subsection{Weak Driving-Context Prior}
Although the nominal baseline already considers context-related variation in gaze, different driving contexts may still make positive and negative deviations unequally plausible. We additionally introduce a bounded context-dependent prior adjustment to specify how the detector's directional evidence is moderated across driving conditions.


After normalizing both quantities over the training range, a scalar context feature $\phi(c)\in[0,1]$ is constructed as
\begin{equation}
\phi(c)=\kappa_n(c)\left(0.5+0.5\,v_n(c)\right),
\end{equation}
where $\kappa_n(c)$ and $v_n(c)$ denote the normalized curvature and speed, respectively. The prior logits are then defined as
\begin{equation}
\ell_{\mathrm{pos}}(c)=\beta_{\mathrm{pos}}+\lambda_{\mathrm{pos}}\phi(c),
\end{equation}
\begin{equation}
\ell_{\mathrm{nom}}(c)=0,
\end{equation}
\begin{equation}
\ell_{\mathrm{neg}}(c)=\beta_{\mathrm{neg}}-\lambda_{\mathrm{neg}}\phi(c),
\end{equation}
where $\beta_{\mathrm{pos}}$ and $\beta_{\mathrm{neg}}$ are the baseline log odds relative to the nominal at $\phi(c)=0$, while $\lambda_{\mathrm{pos}}$ and $\lambda_{\mathrm{neg}}$ control the directional context adjustment. The prior probabilities are then obtained by a softmax transformation as
\begin{equation}
\begin{split}
&\left[
\begin{array}{ccc}
P_{\mathrm{pos}}^{\mathrm{prior}}(c),&
P_{\mathrm{nom}}^{\mathrm{prior}}(c),&
P_{\mathrm{neg}}^{\mathrm{prior}}(c)
\end{array}
\right] \\
&\quad =
\operatorname{softmax}\!\left(
\ell_{\mathrm{pos}}(c),
\ell_{\mathrm{nom}}(c),
\ell_{\mathrm{neg}}(c)
\right).
\end{split}
\end{equation}

Note that this prior is intentionally weak. Its purpose is not to override the observed-nominal discrepancy, but only to provide mild contextual information. For this reason, this adjustment is introduced once as a distance-weighted average within the evidence window, rather than repeatedly accumulated with every sample.


\subsection{Directional Probability-Ratio Evidence Accumulation}
Instantaneous region probabilities do not describe how evidence develops over the road trajectory because a single fluctuation may produce a transient increase in one region without indicating a meaningful behavioral departure. The detector evaluates the evidence for positive and negative deviation relative to the nominal hypothesis and accumulates that evidence over a spatial window. The instantaneous log probability ratio against the nominal region is defined as


\begin{equation}
\log L_q(s)
=
\log\!\left(
\frac{P_q(s)+\epsilon}
{P_{\mathrm{nom}}(s)+\epsilon}
\right),
\end{equation}
where $\epsilon>0$ is a small numerical stabilizer. To ensure consistency with the direction of the mean deviation, evidence is contributed only when the mean lies beyond the corresponding boundaries. Define
\begin{equation}
\mathbb{I}_\mathrm{pos}(s)=
\mathbf{1}\!\left(\mu_d^{n}(s)>b_\mathrm{pos}(s)\right),
\end{equation}
\begin{equation}
\mathbb{I}_\mathrm{neg}(s)=
\mathbf{1}\!\left(\mu_d^{n}(s)<-b_\mathrm{neg}(s)\right).
\end{equation}
The instantaneous directional evidence is then
\begin{equation}
e_q(s)=
\mathbb{I}_q(s)\,
\max\!\left(0,\log L_q(s)\right).
\end{equation}

Let $W_E(s)$ denote a trailing evidence window of length $L_E$, $\Delta s_i(s)$ be the portion of valid traveled interval $i$, and $\Delta s_{\mathrm{ref}}$ be a reference distance. The accumulated evidence is
\begin{equation}
E_q(s)
=
\sum_{i\in W_E(s)}
\frac{\Delta s_i(s)}{\Delta s_{\mathrm{ref}}}\,
e_q(s_i),
\end{equation}
where distance weighting accounts for variations in spatial sampling density. The weak context prior is incorporated once per window as a distance-weighted prior correction relative to the nominal probability:
\begin{equation}
\bar{C}_q(s)=
\frac{\displaystyle\sum_{i\in W_E(s)}\Delta s_i(s)\,\log
\left[
\frac{P_q^{\mathrm{prior}}\!\left(c(s_i)\right)}
{P_{\mathrm{nom}}^{\mathrm{prior}}\!\left(c(s_i)\right)}
\right]
}{\displaystyle\sum_{i\in W_E(s)}\Delta s_i(s)
},
\label{eq:weighted_prior_log_ratio}
\end{equation}
where the overbar denotes the same distance-weighted average over $W_E(s)$. The final scores are therefore
\begin{equation}
S_q(s)
=
E_q(s)+\bar{C}_q(s).
\end{equation}

The resulting score is an operational aggregation of directional probability ratios with a context adjustment. Spatial accumulation combines the magnitude and spatial extent of directional evidence. 
Fig.~\ref{fig:figure 3c} shows the resulting accumulated scores for representative examples.


\subsection{Decision Logic and Alarm Qualification}
The raw directional alarm requires both a threshold crossing and a mean deviation in the corresponding direction:
\begin{equation}
A_q(s)=\mathbb{I}_q(s)\mathbf{1}(S_q>H_q),
\end{equation}
where $H_{pos}$ and $H_{neg}$ are the directional thresholds. Since the two mean-deviation gates are mutually exclusive, positive and negative detections cannot happen simultaneously at a given road position. If neither score exceeds its corresponding threshold, the detector returns no detected deviation.

A separate distance-based rule determines whether raw alarms qualify as a detected deviation. A detection is counted if the same directional raw alarm either persists continuously for at least $L_\mathrm{cont}$ or occupies at least $L_\mathrm{acc}$ within a traveled window of $L_\mathrm{roll}$. Let $\mathcal{A}_q$ be the set of valid traveled intervals whose two endpoints both carry a raw alarm $A_q$ in direction $q$. The accumulated alarm distance is
\begin{equation}
D_q(s)=
\sum_{J \in \mathcal{A}_q}
\left|
J \cap [s-L_{\mathrm{roll}},\,s]
\right|,
\label{eq:accumulated_alarm_distance}
\end{equation}
where $J\cap [s-L_{\mathrm{roll}},\,s]$ denotes the length of the overlap between alarm interval $J$ and the trailing spatial window. Only connected valid intervals contribute. Non-alarming intervals interrupt continuous persistence but may separate alarm intervals contributing to the rolling-distance criterion.

For an evaluable unit $U$, a directional detection is recorded
\begin{equation}
\max_{s \in U} R_q(s)
\geq
L_{\mathrm{cont}}
\quad
\text{or}
\quad
\max_{s \in U} D_q(s)
\geq
L_{\mathrm{acc}},
\label{eq:directional_detection_condition}
\end{equation}
where $R_q(s)$ is the raw-alarm distance. Alarm qualification is evaluated within the unit, with exclusions and discontinuities respected. This rule allows intermittent but repeated departures to qualify while distinguishing them from isolated threshold crossings. 
As shown in Fig.~\ref{fig:figure 3c}, the negative score accumulates positively over the curved segments, but it still remains below $H_{\mathrm{neg}}$. Meanwhile, the positive score almost stays near or below zero because $P_{\mathrm{pos}}$ rarely exceeds $P_{\mathrm{nom}}$, even though the weak context prior becomes gradually more favorable to positive interpretations as curvature increases. Consequently, as verified in Fig.~\ref{fig:figure 3d}, neither positive nor negative deviation is detected in nominal driving. The parameters in Table~\ref{tab:parameters} were selected empirically and used across participants and scenarios. The directional thresholds define a personalizable operating point for the false-alarm sensitivity tradeoff.


\begin{table}[t]
\centering
\caption{Parameters of the proposed deviation detector.}
\label{tab:parameters}
\small
\setlength{\tabcolsep}{4pt}
\renewcommand{\arraystretch}{1.08}
\vspace{-2mm}
\begin{tabular}{@{}llc@{}}
\toprule
Parameter & Description & Value \\
\midrule
$(H_{\mathrm{pos}},H_{\mathrm{neg}})$
& Evidence thresholds & $(17,25)$ \\

$(\rho_{\mathrm{pos}},\rho_{\mathrm{neg}})$
& Boundary factors & $(0.3,0.4)$ \\

$\beta_{\mathrm{pos}}=\beta_{\mathrm{neg}}$
& Baseline prior log-odds & $\log(0.10/0.80)$ \\

$\lambda_{\mathrm{pos}}=\lambda_{\mathrm{neg}}$
& Context modulation & $0.80$ \\

$L_E$
& Evidence window & $10\,\mathrm{m}$ \\

$\Delta s_{\mathrm{ref}}$
& Reference distance & $1\,\mathrm{m}$ \\

$L_{\mathrm{cont}}$
& Continuous alarm distance & $10\,\mathrm{m}$ \\

$L_{\mathrm{acc}}$
& Cumulative alarm distance & $15\,\mathrm{m}$ \\

$L_{\mathrm{roll}}$
& Alarm qualification window & $30\,\mathrm{m}$ \\
\bottomrule
\end{tabular}
\vspace{-5mm}
\end{table}

\section{Experimental Validation and Results}

\subsection{Participant-Specific Selection and Model Validation}
\begin{table*}[t]
\centering
\caption{Participant Characteristics, Selected Measures, and Model Validation Results.}
\label{tab:table 2}

\small
\setlength{\tabcolsep}{3pt}
\renewcommand{\arraystretch}{1.15}
\vspace{-2mm}
\begin{tabular}{
@{}
c
c
c
c
>{\raggedright\arraybackslash}p{6.3cm}
>{\raggedright\arraybackslash}p{2.4cm}
c
c
c
@{}
}
\toprule
\makecell{Participant} &
\makecell{Gender} &
\makecell{Driving\\Frequency} &
\makecell{ADAS\\Experience} &
\makecell{Questionnaire Items} &
\makecell{Gaze Indicators} &
$R^2$ &
RMSE &
MAE \\

\midrule

Participant 1
& Female & 1--2/week & None
& Physical, Frustration
& CCF, DSE
& 0.825 & 0.904 & 0.766 \\

Participant 2
& Male & 5--6/week & Moderate
& Effort, Attentional
& CCF, MSR
& 0.802 & 0.947 & 0.736 \\

Participant 3
& Male & 1--2/week & Moderate
& Mental, Physical, Effort, Frustration, Attentional
& ORR, COV
& 0.809 & 0.960 & 0.750 \\

Participant 4
& Male & 1--2/week & Low
& Mental, Physical, Effort, Frustration, Attentional
& ORR, COV
& 0.795 & 1.000 & 0.876 \\

Participant 5
& Male & 6--7/week & Moderate
& Physical, Effort
& CCF, MSR, DSE
& 0.782 & 0.988 & 0.711 \\

Participant 6
& Male & 3--4/week & Moderate
& Effort, Frustration, Attentional
& MSR, ORR, COV
& 0.688 & 1.100 & 0.967 \\

Participant 7
& Female & 6--7/week & Low
& Physical, Effort, Frustration
& COV
& 0.813 & 0.872 & 0.692 \\

Participant 8
& Male & 3--4/week & Low
& Mental, Physical, Effort, Frustration
& COV, DSE
& 0.848 & 0.863 & 0.764 \\

Participant 9
& Male & 1--2/week & Moderate
& Effort, Attentional
& CCF, MSR
& 0.751 & 1.097 & 0.789 \\

Participant 10
& Female & 5--6/week & High
& Mental, Effort
& CCF, COV
& 0.887 & 0.741 & 0.666 \\

Participant 11
& Female & 1--2/week & Moderate
& Physical, Effort, Frustration
& ORR, COV
& 0.791 & 0.996 & 0.702 \\

Participant 12
& Female & 6--7/week & Low
& Mental, Physical, Effort, Frustration, Attentional
& MSR, ORR, COV
& 0.811 & 0.939 & 0.764 \\

\bottomrule
\end{tabular}
\vspace{-5mm}
\end{table*}

Table~\ref{tab:table 2} summarizes participant characteristics, selected questionnaire items and gaze indicators, and the nominal model's validation results. The selected subsets vary across drivers. This indicates that even under the same driving context, the subjective dimensions that best reflect visual task demand and the gaze dynamics that best explain those dimensions may differ substantially. 
\emph{Effort} was retained for 11 of the 12 participants, and \emph{Physical} and \emph{Frustration} were each chosen for 8 drivers. This may suggest that intervention-related burden may often manifest through effort-, physical-, and frustration-related demand components. Among the gaze indicators, COV was selected most frequently, appearing in 8 of the 12 participants; CCF, MSR, and ORR each appeared in 5, and DSE in 3 of the 12 participants. These results illustrate the diversity of the fitted representations. Some drivers were characterized primarily by gaze alternation and scanning (CCF and MSR), whereas others were represented by off-road gaze or lateral dispersion (ORR and COV). The selection results support describing supervisory gaze through participant-specific combinations of behavioral measures. 


To examine the relationship between the nominal representation and perceived monitoring demand, the five survey items were standardized and summarized by principal component analysis (PCA) to avoid redundancy. An ordinary least-squares association was fitted between their first principal component (PC1) and the nominal-model predictions. Across participants, the mean $R^2$ was 0.8000, with values from 0.688 to 0.887. 11 participants had $R^2>0.75$, demonstrating that $f^n(r,v)$ captured the dominant variation in perceived visual task demand. The root mean square error (RMSE) and mean absolute error (MAE) on PC1 of the survey results were also stable, with mean values of 0.951 and 0.765. Therefore, these results demonstrate an association between the fitted nominal gaze and the dominant variation in perceived visual task demand.


\subsection{Model Evaluation at Held-out Condition from Estimation}
\begin{table}[t]
\centering
\caption{Observed-nominal gaze agreement at 55 kph across all participants ($\pm$ standard deviation).}
\label{tab:table 3}
\renewcommand{\arraystretch}{1.1}
\vspace{-2mm}
\begin{tabular}{lccc}
\toprule
\textbf{Road Segment} & \textbf{Agreement Rate} & \textbf{Mean Agreement Margin} \\
\midrule
Straight & \(0.976 \pm 0.057\) & \(0.114 \pm 0.157\) \\
\(r=30\) & \(0.992 \pm 0.029\) & \(0.489 \pm 0.163\) \\
\(r=20\) & \(0.870 \pm 0.109\) & \(0.657 \pm 0.176\) \\
\(r=10\) & \(0.733 \pm 0.125\) & \(0.875 \pm 0.344\) \\
\bottomrule
\end{tabular}
\vspace{-5mm}
\end{table}

The 55 kph condition was excluded from estimation of both models but provided nominal straight-road data for speed-specific affine calibration ~\eqref{eq:observed_model_calibration}. The resulting coefficients were used for the externally induced scenarios at the same speed. This evaluation examines held-out speed performance. For each participant and road geometry, agreement was assessed using valid spatial windows. A window satisfied the agreement criterion when zero lies within the 95\% uncertainty band: 

\begin{equation}
    |\mu_{d}^n(s_i)| \le 1.96\, \sigma_d^n(s_i).
\end{equation}

Based on this criterion, we define two validation metrics. The first is the agreement rate,
\begin{equation}
\text{Agreement rate}=
\frac{1}{N}
\sum_{i=1}^{N}
\mathbf{1}
\left(
\left|
\mu_d^{n}(s_i)
\right|
\leq
1.96\,\sigma_d^{n}(s_i)
\right),
\end{equation}
as the fraction of valid windows satisfying the 95\% agreement condition. The second is the mean agreement margin,
\begin{equation}
\text{Mean agreement margin}=
\frac{1}{N}
\sum_{i=1}^{N}
\frac{
\left|
\mu_d^{n}(s_i)
\right|
}{
1.96\,\sigma_d^{n}(s_i)
},
\end{equation}
where $i$ is the $i$-th valid window and $N$ is the number of valid windows, and this metric indicates the magnitude of the discrepancy relative to the band half-width. A value below one implies that the average discrepancy remains within the 95\% agreement band, and smaller values show stronger agreement.

Table~\ref{tab:table 3} illustrates 55 kph validation results across the four road segments, where $r$ denotes the curve radius. The agreement is strongest in the straight and mild-curvature segments. As the curvature increases, the mismatch becomes larger, but the results remain interpretable. The tighter curves produced more frequent departures from zero under the stated uncertainty approximation. Such departures may reflect changes in supervisory gaze, interventions that interrupt nominal automation, or limitations of the baseline and uncertainty models. However, most of these cases coincided with preventive driver interventions, which will be discussed in Sec.~\ref{sec:intervention_auxiliary_eval}.

\subsection{Representative Detection Results}
\begin{figure*}[!t]
  \centering

  \subfloat[]{\includegraphics[width=0.48\textwidth]{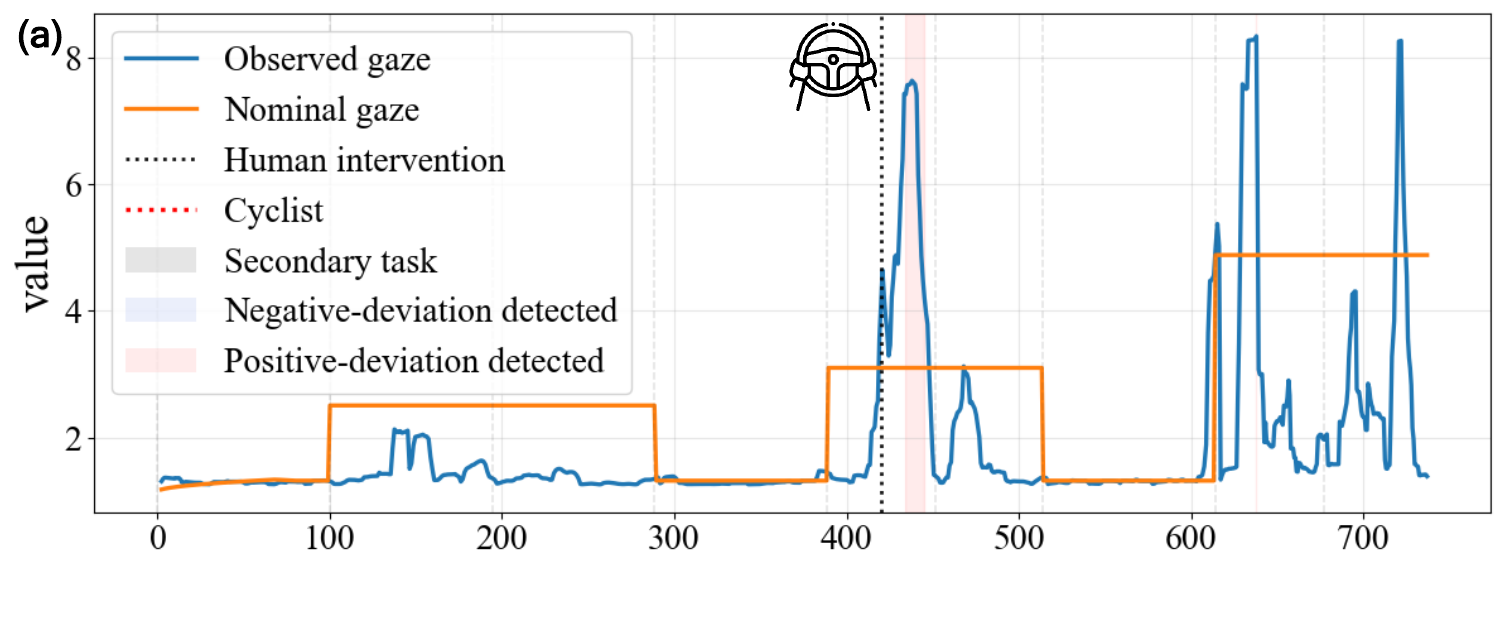}\label{fig:figure 4a}}
  \hfill
  \subfloat[]{\includegraphics[width=0.48\textwidth]{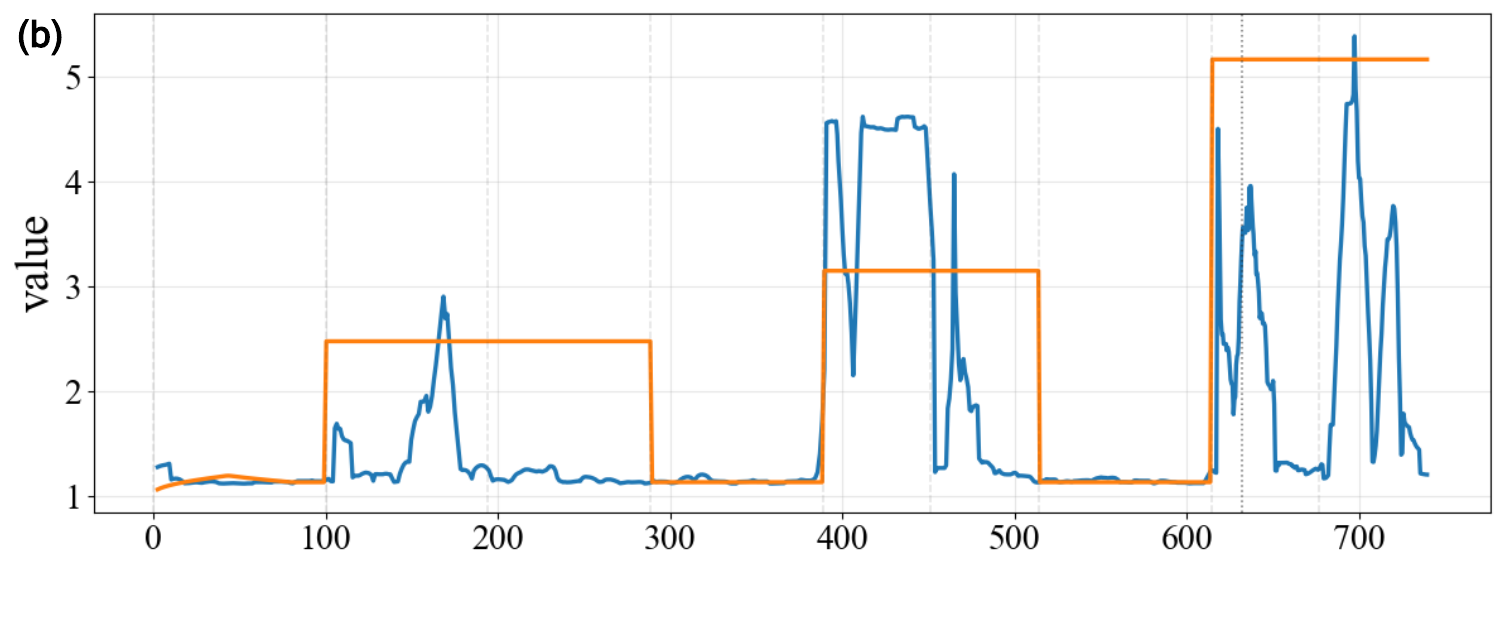}\label{fig:figure 4b}}\\[-13mm]

  \subfloat[]{\includegraphics[width=0.48\textwidth]{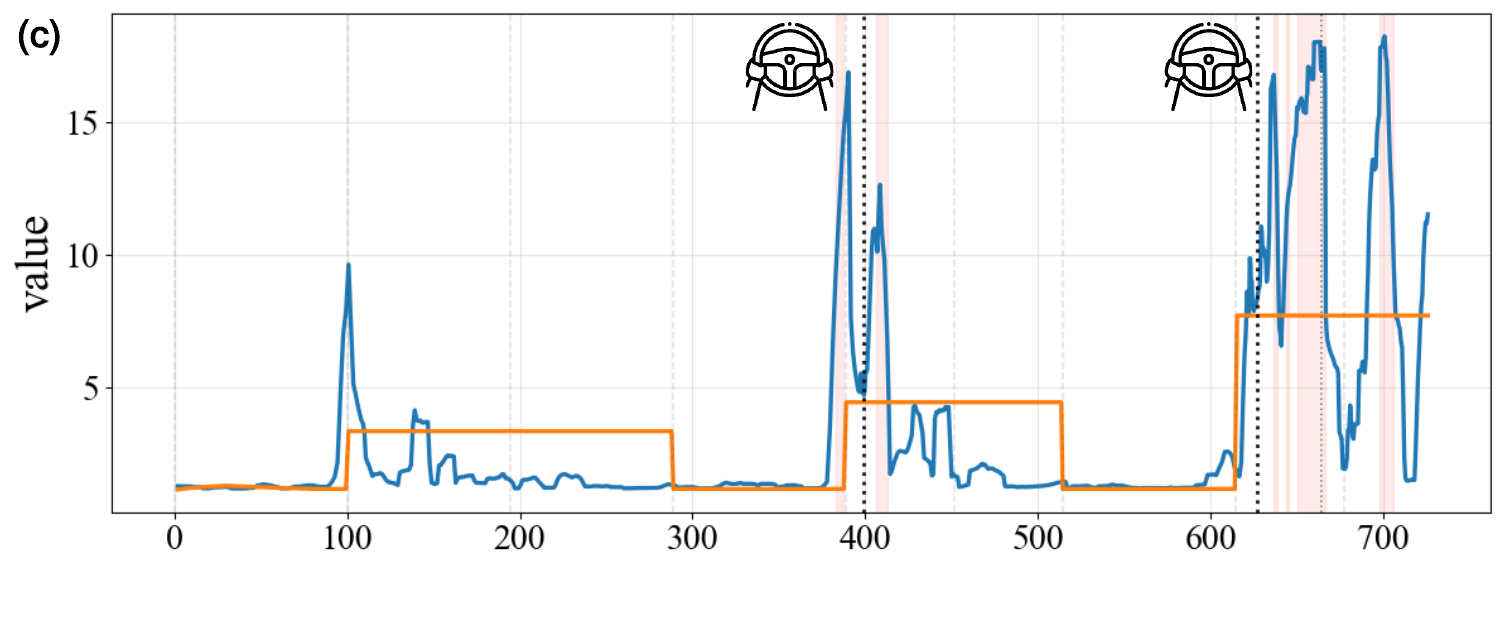}\label{fig:figure 4c}}
  \hfill
  \subfloat[]{\includegraphics[width=0.48\textwidth]{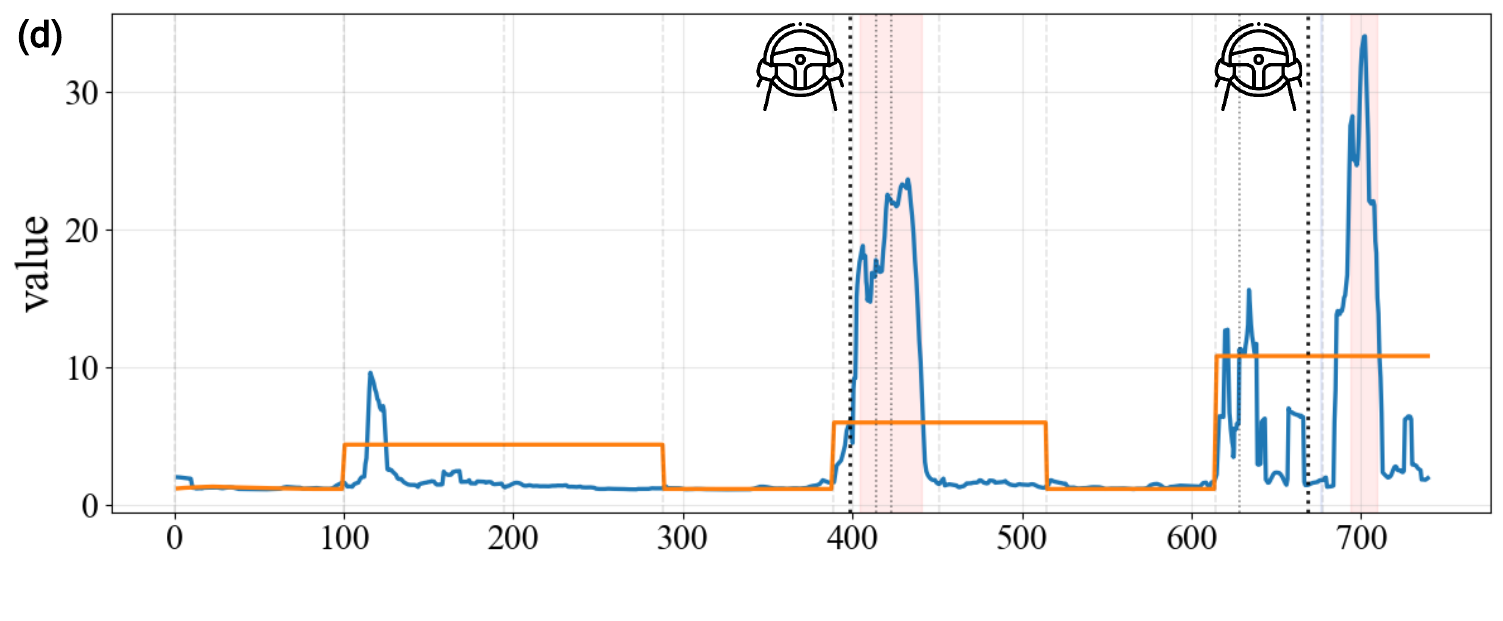}\label{fig:figure 4d}}\\[-13mm]

  \subfloat[]{\includegraphics[width=0.48\textwidth]{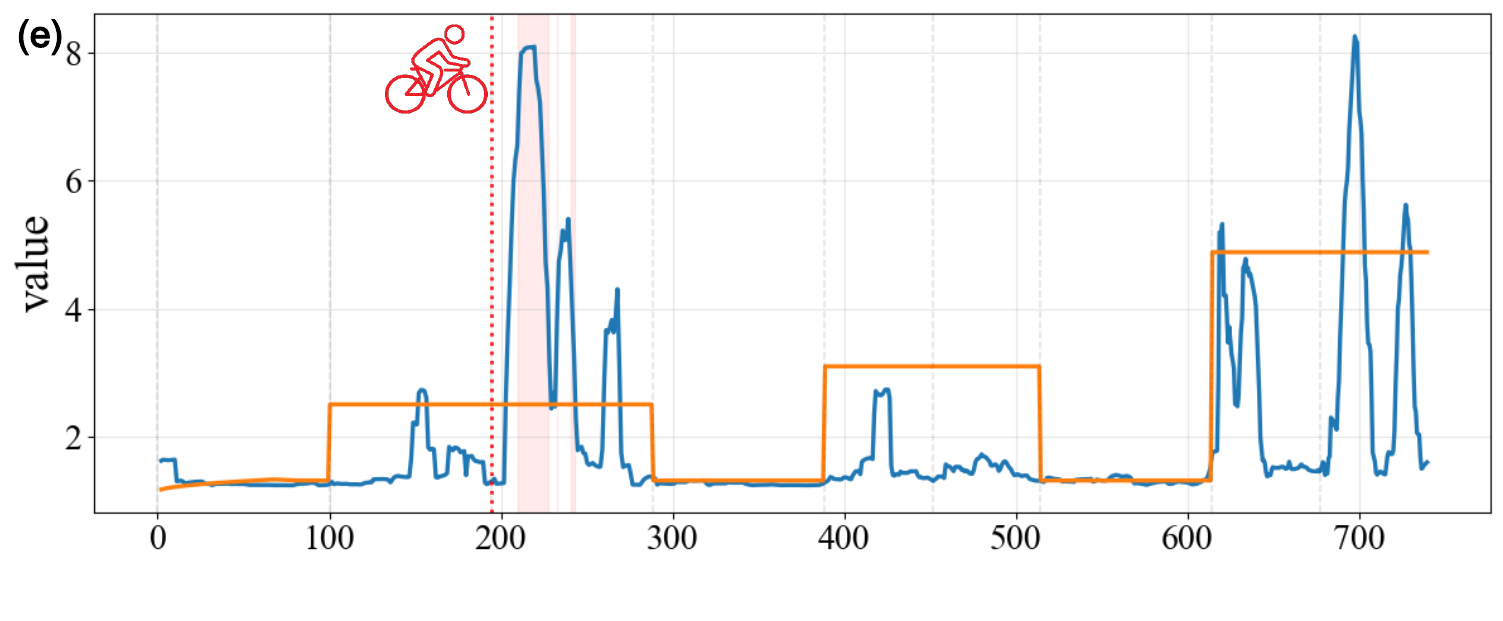}\label{fig:figure 4e}}
  \hfill
  \subfloat[]{\includegraphics[width=0.48\textwidth]{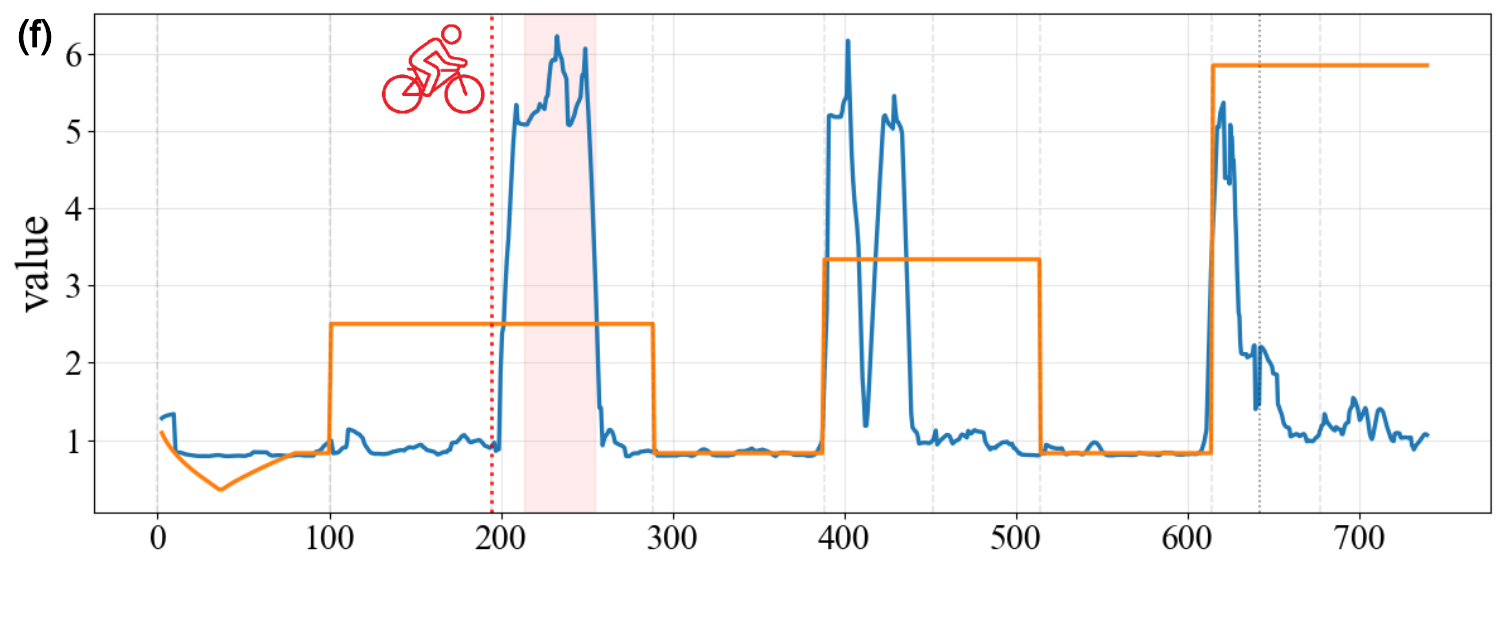}\label{fig:figure 4f}}\\[-13mm]

  \subfloat[]{\includegraphics[width=0.48\textwidth]{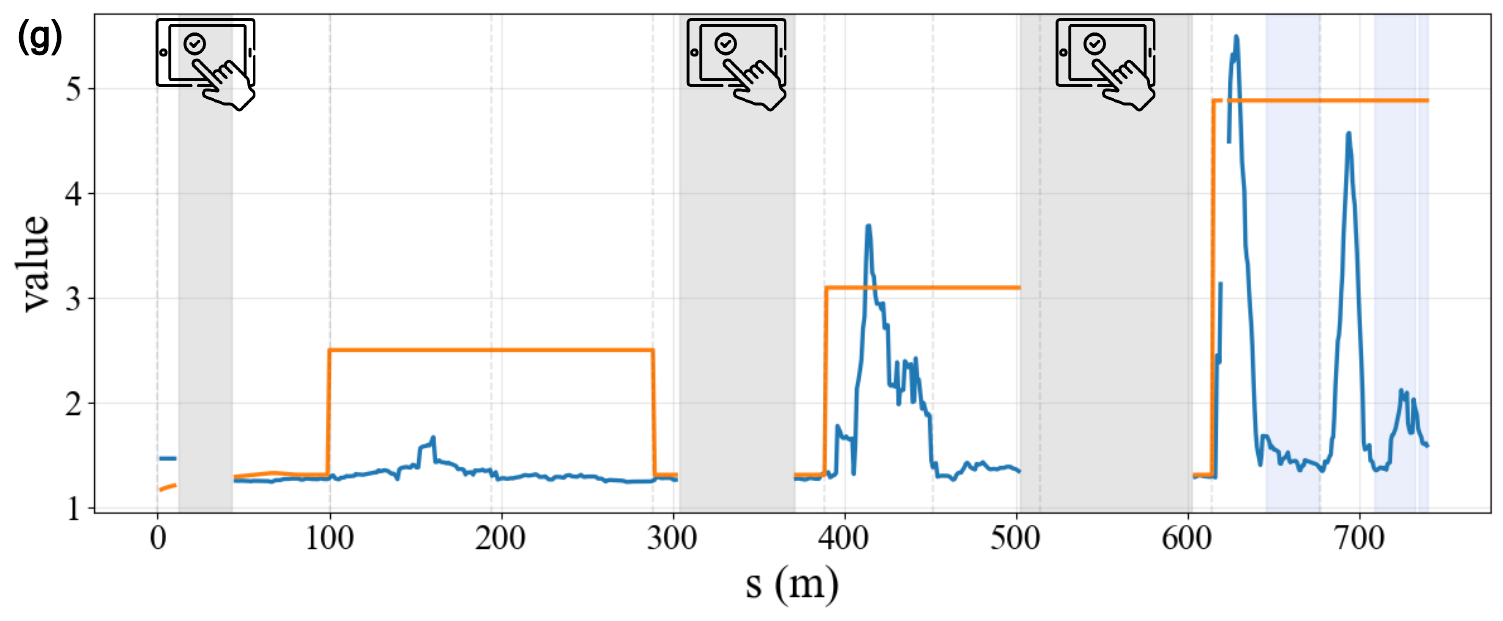}\label{fig:figure 4g}}
  \hfill
  \subfloat[]{\includegraphics[width=0.48\textwidth]{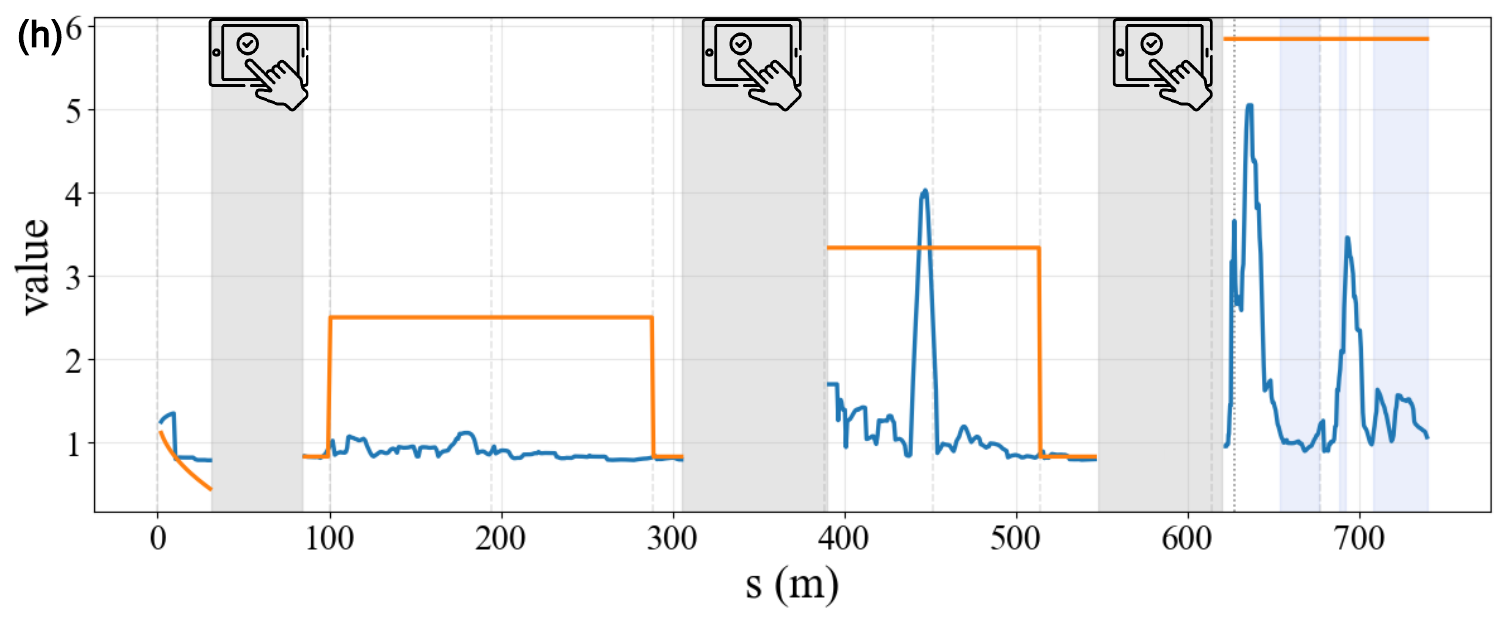}\label{fig:figure 4h}}
\vspace{-8mm}
  \caption{Representative supervisory-gaze profiles and detection results across nominal and induced scenarios. 
  (a) 40 kph nominal driving. (b) 50 kph nominal driving. (c) 60 kph nominal driving. (d) 70 kph nominal driving. (e) 40 kph cyclist. (f) 55 kph cyclist. (g) 40 kph secondary task. (h) 55 kph secondary task.}
  \label{fig:figure 4}
  \vspace{-3mm}
\end{figure*}

\begin{figure*}[t]
\centering
\includegraphics[width=\textwidth]{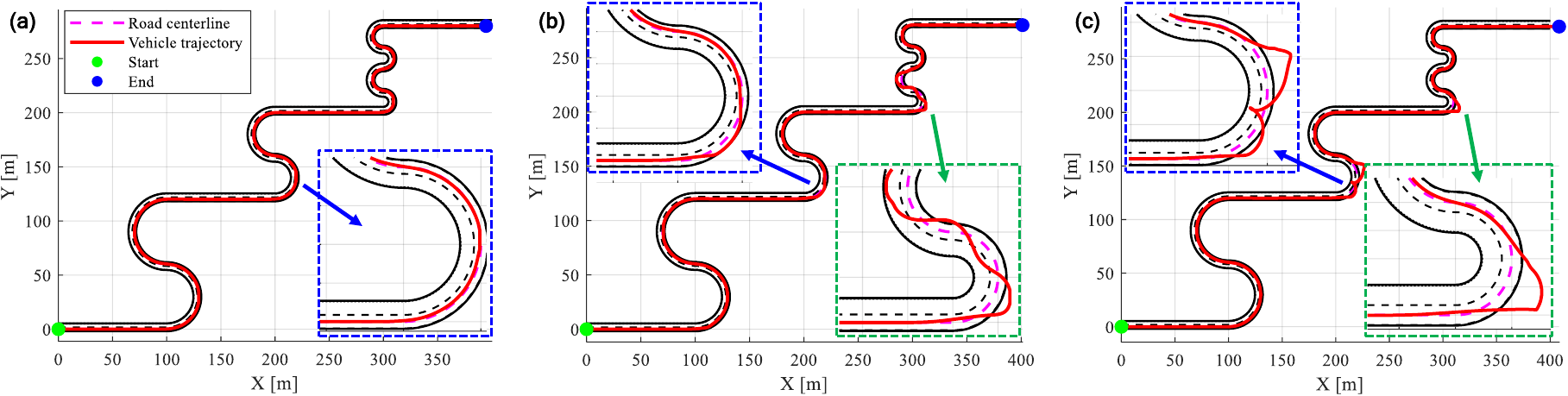}
\vspace{-7mm}
\caption{Vehicle trajectories of representative internally induced deviations. (a) 40 kph nominal driving. (b) 60 kph nominal driving. (c) 70 kph nominal driving.}
\label{fig:figure 5}
\vspace{-4mm}
\end{figure*}

Fig.~\ref{fig:figure 4} describes all detection results for a representative participant. An interesting observation is that nominal-session examples, where there were no externally introduced triggers, had some intervention-associated gaze changes. In the 40 kph run in Fig.~\ref{fig:figure 4a}, a positive deviation was detected in the medium curvature segment. No deviation was detected in the 50 kph nominal run in Fig.~\ref{fig:figure 4b}. In the 60 kph and 70 kph nominal driving in Fig.~\ref{fig:figure 4c} and Fig.~\ref{fig:figure 4d}, positive detections appeared in the medium- and high-curvature segments. These events were not externally induced, but emerged internally from the driver--automation interaction itself. 

Fig.~\ref{fig:figure 4e} and Fig.~\ref{fig:figure 4f} present positive deviations following cyclist appearance at 40 and 55 kph. Although the context prior was intentionally least favorable to a positive interpretation in the lowest curved segment, the detector successfully identified the cyclist-induced deviations. Fig.~\ref{fig:figure 4g} and Fig.~\ref{fig:figure 4h} show the secondary-task detection results. Direct tablet-interaction intervals, indicated in gray, were excluded from gaze evaluation. After the final task interaction, observed gaze remained below the nominal baseline over portions of the final curved segments at both speeds. In the secondary task design, the randomly repeated game request and the need to remember the previous color imposed cumulative distraction and working memory load, and the detector captured this progressive supervisory gaze withdrawal in a manner consistent with its uncertainty-aware evidence-accumulation logic. Across these examples, the shaded detections reflect the complete decision process.

\begin{figure*}[!t]
\centering
\includegraphics[width=\textwidth]{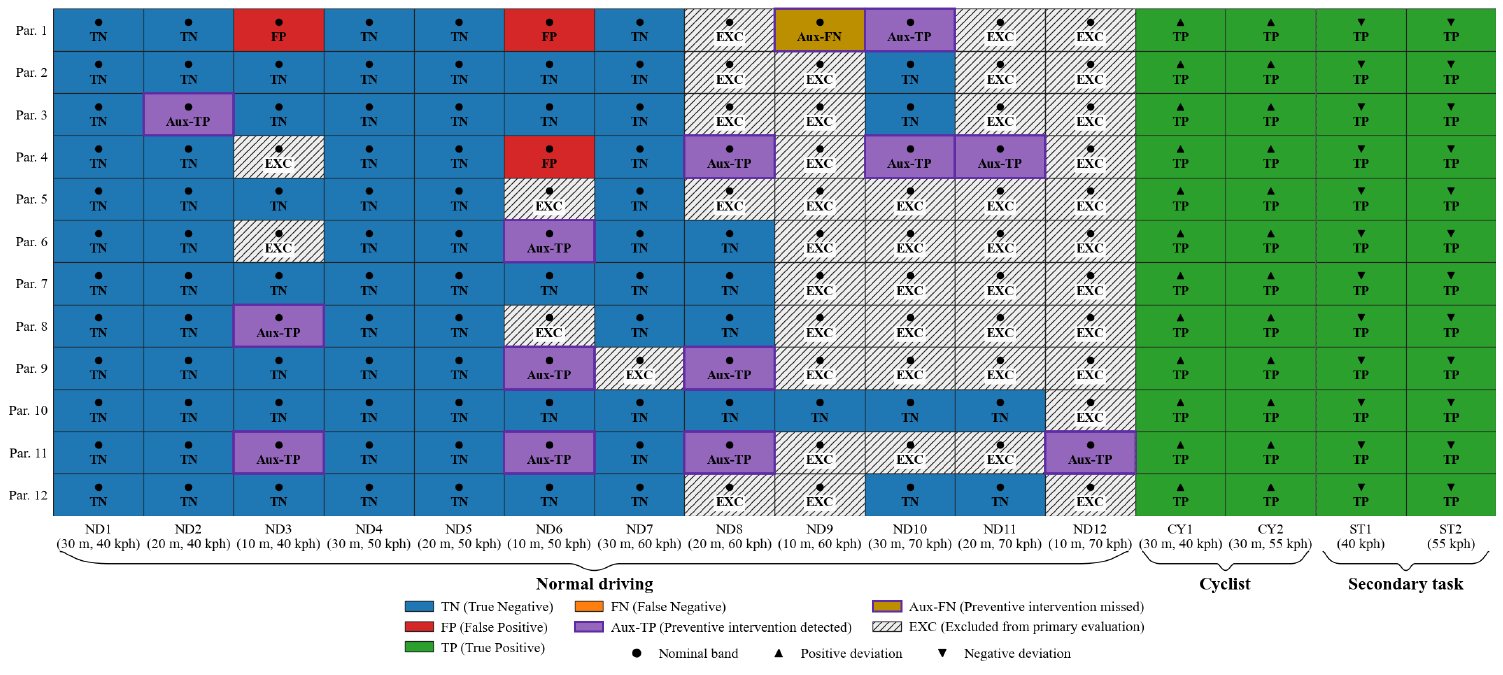}
\vspace{-9mm}
\caption{Overall detection performance across all subjects. Par. denotes each participant. ND represents the nominal driving sessions, CY denotes the cyclist sessions, and ST describes the secondary task sessions. Each cell represents one evaluation unit.}
\label{fig:figure 6}
\vspace{-4mm}
\end{figure*}

\subsection{Intervention-Associated Auxiliary Evaluation}
\label{sec:intervention_auxiliary_eval}
Fig.~\ref{fig:figure 5} provides vehicle-trajectory context results for the intervention-associated detections in the nominal sessions. In the 40 kph examples in Fig.~\ref{fig:figure 4a}, the recorded intervention occurred without a lane departure. This case was retained as an auxiliary intervention event. The driver briefly intervened through steering input, indicating a \emph{preventive intervention} rather than a reactive takeover after automation failure, which is natural in ADAS operation. This defensive behavior does not establish that an intervention was necessary or that a subsequent lane departure would otherwise have happened. The associated positive gaze detection provides evidence that the framework can respond to intervention-related and internally induced behavioral changes in the absence of an externally introduced trigger. The 60 and 70 kph examples from Figs.~\ref{fig:figure 4c} and~\ref{fig:figure 4d} involved lane departures with loss of stable lane-keeping, suggesting abnormal or not automated driving due to automation failure or severe distrust. Once nominal LKA is violated, gaze may respond to both the vehicle deviation and the driver's control action, making it complicated to interpret against a nominal automation reference. These conditions were excluded and labeled as EXC rather than counted as ordinary nominal false alarms, whereas preventive interventions without lane departures were retained as an auxiliary (Aux) validation.


\subsection{Aggregate Detection Results}
The overall detection results across participants are shown in Fig.~\ref{fig:figure 6}. For nominal driving, a detection was counted as a false positive (FP), and no detection as a true negative (TN). For a cyclist or secondary-task event, a detection was counted as a true positive (TP), and no detection as a false negative (FN). Preventive-intervention units were reported separately as Aux-TP or Aux-FN. EXC did not enter the performance evaluation. Each evaluable unit contributes one result.


The proposed detector responded in all 24 cyclist and all 24 secondary task event units. It produced 3 FP results among the 84 normal units, corresponding to 3.6\%, and detected 13 of the 14 Aux intervention units, corresponding to 92.9\%. The two nominal FPs and the single auxiliary miss occurred for Participant 1, who drove infrequently and reported no prior ADAS experience, as shown in Table~\ref{tab:table 2}. One FP was observed for Participant 4, who also drove infrequently and had low ADAS experience. Participant 10 had high driving frequency and ADAS experience, with no interventions except in the most demanding road context, where automation failed. These results show high event-response rates with relatively few false alarms in the evaluated dataset. Furthermore, they show that performance was not uniform across all drivers and contexts. This supports the need for personalization: even under the same driving context, drivers may differ in supervisory gaze style, intervention tendency, and trust in automation.

\subsection{Comparison and Ablation Analysis}

\begin{table*}[t]
\centering
\caption{Detection performance under matched comparison conditions and the additional 55 kph evaluation.}
\label{tab:table 4}
\small
\setlength{\tabcolsep}{2.5pt}
\renewcommand{\arraystretch}{1.12}
\vspace{-2mm}
\begin{tabular*}{\textwidth}{@{\extracolsep{\fill}}llcccc@{}}
\toprule
\multicolumn{6}{l}{\textbf{(A) Matched comparisons}}\\
\midrule
Comparison & Method & \shortstack{Normal FP / Curves}
& \shortstack{Cyclist detected / Curves}
& \shortstack{Secondary-task detected / Curves}
& \shortstack{AUX detected / Curves}\\
\midrule
Residual & Proposed & 1/53 & 24/24 & 24/24 & 10/11\\
& Residual & 18/53 & 20/24 & 6/24 & 8/11\\
\addlinespace[2pt]
RBF-SVM & Proposed & 2/53 & 12/12 & 12/12 & 10/11\\
& RBF-SVM & 24/53 & 11/12 & 10/12 & 6/11\\
\addlinespace[2pt]
Isolation Forest & Proposed & --- & 24/24 & 24/24 & ---\\
& Isolation Forest & --- & 18/24 & 15/24 & ---\\
\bottomrule
\end{tabular*}
\par\smallskip
\begin{minipage}{\textwidth}
\footnotesize\raggedright
\end{minipage}
\par\medskip
\vspace{-4.25mm}
\begin{tabular*}{\textwidth}{@{\extracolsep{\fill}}lccc@{}}
\toprule
\multicolumn{4}{l}{\textbf{(B) Additional common 55 kph evaluation}}\\
\midrule
Method & Normal FP / Curves
& Cyclist detected / Curves
& Secondary-task detected / Curves\\
\midrule
Proposed & 3/27 & 12/12 & 12/12\\
Residual + persistence & 12/27 & 9/12 & 3/12\\
RBF-SVM & 17/27 & 11/12 & 10/12\\
Isolation Forest & 13/27 & 10/12 & 8/12\\
\bottomrule
\end{tabular*}
\par\smallskip
\vspace{-4mm}
\end{table*}

\begin{table*}[t]
\centering
\caption{Detection performance in the ablation analysis.}
\label{tab:table 5}
\small
\setlength{\tabcolsep}{2.5pt}
\renewcommand{\arraystretch}{1.12}
\vspace{-2mm}
\begin{tabular*}{\textwidth}{@{\extracolsep{\fill}}lcccc@{}}
\toprule
Configuration& \shortstack{Normal FP / Curves}
& \shortstack{Cyclist detected / Curves}
& \shortstack{Secondary-task detected / Curves}
& \shortstack{AUX detected / Curves}\\
\midrule
Proposed & 3/84 & 24/24 & 24/24 & 13/14\\
No context-dependent $f$ & 8/84 & 9/24 & 4/24 & 10/14\\
No evidence accumulation & 5/84 & 8/24 & 3/24 & 7/14\\
Fixed uncertainty & 15/84 & 16/24 & 15/24 & 9/14\\
Context-independent prior & 3/84 & 22/24 & 24/24 & 12/14\\
\bottomrule
\end{tabular*}
\par\smallskip
\begin{minipage}{\textwidth}
\footnotesize\raggedright
\end{minipage}
\vspace{-6mm}
\end{table*}

The proposed detector was compared with a normalized-residual detector, a radial basis function (RBF)-support vector machine (SVM), and isolation forest (IF). Three complementary baselines were selected to examine different characteristics of deviation detection: a normalized-residual detector for observed-nominal discrepancy thresholding, an RBF-SVM for supervised event classification, and IF for anomaly detection learned from only nominal data. The residual detector used direction-specific cutoffs derived from nominal 50 kph calibration data. The RBF-SVM was trained using the designated nominal, cyclist, and secondary-task data at 40 kph. It used $C=1$ as the regularization parameter controlling the tradeoff between margin width and training error penalties, with a decision threshold of zero. IF was fitted to nominal data at 40, 60, and 70 kph, with its anomaly-score cutoff obtained from nominal 50 kph data. With a total nominal tail fraction of $\alpha=0.05$, the residual rule allocated $\alpha/2$ to each direction, while IF used a one-sided 95\% anomaly-score cutoff.

Table\hyperref[tab:table 4]{~\ref*{tab:table 4}(A)} reports matched comparisons with the corresponding comparison methods. Against the residual detector, the proposed method produced only one false alarm in 53 matched nominal driving conditions, compared with 18 for the residual method. Furthermore, the residual detector detected 20 of 24 cyclists and 6 of 24 secondary-task events. This result indicates that the tested normalized-residual cutoff did not reproduce the detection behavior of the complete probabilistic evidence framework. The RBF-SVM retained high event-detection rates (11 of 12 cyclist and 10 of 12 secondary-task events). Its main difference from the proposed method was the normal-condition alarm burden: 24 of 53 matched curves produced FP results, compared with 2 for the proposed detector. In this result, strong event response could not translate into comparable selectivity during nominal driving. IF detected 18 of 24 cyclist and 15 of 24 secondary-task events. Its main nominal runs were used for fitting or cutoff calibration, so Table\hyperref[tab:table 4]{~\ref*{tab:table 4}(A)} does not present them as an independent nominal comparison. Table\hyperref[tab:table 4]{~\ref*{tab:table 4}(B)} instead provides the common 55 kph condition result. The proposed detector produced 3 FP in 27 nominal contexts (9 EXC), compared with 12 for the residual detector, 17 for RBF-SVM, and 13 for IF. These results did not imply superiority in every participant--context condition. At 55 kph, Participant 1 had no nominal FP with the residual detector, compared with one using the proposed detector. However, the residual detector missed the secondary-task event, which the proposed detector achieved. For Participant 5, the proposed, residual, and RBF-SVM detector all identified both events without a nominal FP. These examples illustrate local tradeoffs and ties underlying the aggregate results. However, the proposed method shows better general performance from an aggregate perspective.

Table~\ref{tab:table 5} examines the component ablation. Replacing the contextualized nominal baseline $f$ with a constant reference reduced cyclist detection responses from 24 to 9 and secondary-task responses from 24 to 4. Removing evidence accumulation reduced these counts to 8 and 3. Using fixed uncertainty increased normal false-positive responses from 3 to 15, while reducing cyclist and secondary-task detection responses to 16 and 15. The effect of context-dependent prior was examined through an isolated ablation by setting $\lambda_{\mathrm{pos}}=\lambda_{\mathrm{neg}}=0$, while retaining all other settings. Cyclist detections decreased from 24 to 22, and detections in auxiliary intervention decreased from 13 to 12. Secondary-task and nominal false positives remained unchanged. These ablation results support the contributions of each component of the designed probability framework to the observed balance between event sensitivity and specificity of the normal condition.

\section{Conclusions}
In this article, we present a personalizable, context-aware framework for modeling supervisory gaze and detecting deviations in vehicle lane-keeping automation. Driver-specific gaze indicators define observed gaze, while a physically motivated function of road curvature and vehicle speed provides a nominal baseline. Bootstrap-based uncertainty estimates are propagated to the observed-nominal discrepancy and incorporated into directional probability-ratio evidence accumulation and alarm qualification for the detector design. Human-in-the-loop experiments demonstrate that the proposed framework achieves good detection performance across various scenarios. Comparison results show favorable event detection responses and nominal false-alarm performance, while the ablation results highlight the roles of the proposed method's components. 
Several aspects remain to be explored. First, validation was conducted in a driving simulator and a set of driving contexts and induced scenarios. Second, the driver-specific models and nominal calibration do not yet consider other factors, such as weather, friction, and traffic density. 

\bibliographystyle{IEEEtran}
\bibliography{references}

\vspace{-38.5pt}
\begin{IEEEbiographynophoto}{Jaeyoon Kim}
is pursuing the Ph.D. degree in mechanical engineering at The University of Texas at Austin, Austin, TX, USA. His research interests include control, modeling, learning, and AI of human-centered mobility systems.
\vspace{-35.5pt}
\end{IEEEbiographynophoto}

\begin{IEEEbiographynophoto}{Junmin Wang}
is the Fletcher Stuckey Pratt Chair Professor of Engineering at The University of Texas at Austin. His research interests include control, modeling, estimation, optimization, and AI for dynamical systems, especially for ground vehicles, robotics, manufacturing, human-centric automation, cyber-physical, and mechatronic systems. He is a Fellow of ASME and SAE.
\end{IEEEbiographynophoto}
\vfill

\end{document}